%% file: paper.tex
\pdfoutput=1
\documentclass[conference,compsoc]{IEEEtran}

\usepackage[english]{babel}
\usepackage[utf8]{inputenc}
\usepackage[T1]{fontenc}
\usepackage{amsfonts, amsmath, amssymb}
\usepackage{mathtools}
\usepackage{cite}
\usepackage{microtype}

\PassOptionsToPackage{table}{xcolor}

\usepackage{graphicx}
\usepackage{listings}
\usepackage{upquote}
\usepackage{multirow}
\usepackage{booktabs}
\usepackage[scaled]{helvet}
\usepackage{pifont}
\usepackage{algorithm}
\usepackage[noend]{algpseudocode}
\usepackage{url}
\usepackage{textcomp}
\usepackage{caption}
\usepackage{xspace}
\usepackage{subcaption}
\usepackage{verbatim}
\usepackage[inline, shortlabels]{enumitem}
\usepackage[table]{xcolor}
\usepackage{hyperref}
\usepackage{flushend}
\usepackage{tikz}
\usetikzlibrary{arrows.meta}

\setlist[itemize]{leftmargin=*}
\setlist[enumerate]{leftmargin=*}

\DeclareRobustCommand{\ttfamily}{\fontfamily{lmtt}\selectfont}

\hypersetup{colorlinks,
  linkcolor=green!75!black,
  citecolor=red!75!black,
  urlcolor=ACMDarkBlue,
  filecolor=ACMDarkBlue}

\input{defs}

\begin{document}
\title{\tool: Automatic Symbolic Verification for Large-Scale Security Protocols}

\author{
\IEEEauthorblockN{%
  Ziyu Mao\IEEEauthorrefmark{1}\IEEEauthorrefmark{2},
  Minghao Li\IEEEauthorrefmark{1},
  Daqian Ding\IEEEauthorrefmark{1},
  Xudong Sun\IEEEauthorrefmark{2}, and
  Yiming Qiu\IEEEauthorrefmark{1}
}
\IEEEauthorblockA{\IEEEauthorrefmark{1}{The University of Hong Kong} \hspace{2em}
  \IEEEauthorrefmark{2}{University of Toronto}}
}

\maketitle
% to also have the page number on the first page (after \maketitle, which resets it)
\thispagestyle{plain}

\begin{abstract}
\input{chapters/0-abstract}
\end{abstract}

\input{chapters/1-intro}

\input{chapters/2-background}

\input{chapters/3-canopy}
\input{chapters/4-evaluation}
\input{chapters/5-observation}

\input{chapters/6-related-work}
\input{chapters/7-conclusion}

\bibliographystyle{IEEEtran}
\bibliography{bib}

\end{document}

%% file: defs.tex
\addto\extrasenglish{%
}

\definecolor[named]{ACMDarkBlue}{cmyk}{1,0.58,0,0.21}
\definecolor{pblue}{rgb}{0.13,0.13,1}
\definecolor{pgreen}{rgb}{0,0.5,0}
\definecolor{pred}{rgb}{0.9,0,0}
\definecolor{pgrey}{rgb}{0.46,0.45,0.48}
\definecolor{ckeyword}{HTML}{7F0055}
\definecolor{ccomment}{HTML}{3F7F5F}

\makeatletter
\newcounter{para}[section]

\newcommand{\para}[2][]{%
  \vspace{1ex}%
  \noindent
  \refstepcounter{para}%
  \def\@tempa{#1}%
  \ifx\@tempa\@empty\else
    \@ifundefined{NR@gettitle}{}{\NR@gettitle{#2}}%
    \label{#1}%
  \fi
  \textbf{#2.}}
\makeatother

\DeclareRobustCommand{\fullcirc}{\tikz[baseline=-0.6ex]{\fill (0,0) circle (0.6ex);}}
\DeclareRobustCommand{\halfcirc}{\tikz[baseline=-0.6ex]{\draw (0,0) circle (0.6ex); \fill (0,0.6ex) arc (90:270:0.6ex) -- cycle;}}
\DeclareRobustCommand{\emptycirc}{\tikz[baseline=-0.6ex]{\draw (0,0) circle (0.6ex);}}
\let\fullcircle\fullcirc % alias: both names give the filled mark

\newcommand{\bnum}[1]{\raisebox{-0.2ex}{\scalebox{1.25}{\ding{\numexpr181+#1\relax}}}}%
\newcommand{\ie}{\emph{i.e.}\xspace}
\newcommand{\eg}{\emph{e.g.}\xspace}
\newcommand{\etal}{\emph{et~al.}\xspace}
\newcommand{\wrt}{\emph{wrt.}\xspace}
\newcommand{\tool}{\text{Canopy}\xspace}
\newcommand{\toolsync}{\ensuremath{\tool_{\texttt{syn}}}\xspace}
\newcommand{\lang}{interaction language\xspace}
\newcommand{\tamarin}{\text{Tamarin}\xspace}
\newcommand{\proverif}{\text{ProVerif}\xspace}
\newcommand{\tcode}[1]{{\small\texttt{#1}}}
\newcommand{\ocode}[1]{\texttt{#1}}
\newcommand{\code}[1]{\ocode{#1}}

\lstdefinestyle{shell}{
  language=bash,
  basicstyle=\ttfamily\footnotesize,
  keywordstyle=\color{ckeyword}\bfseries,
  stringstyle=\color{pgreen},
  commentstyle=\color{ccomment}\itshape,
  morekeywords={grep,sed,awk,tac,sort,uniq,cut,head,tail,tr,xargs,find},
  breaklines=false,
  columns=fullflexible,
  keepspaces=true,
  showstringspaces=false,
}
\newcommand{\shin}[1]{\lstinline[style=shell,basicstyle=\ttfamily\small]{#1}}

\lstdefinelanguage{spthy}{
  morekeywords=[1]{theory,begin,end,rule,lemma,axiom,restriction,functions,
    equations,builtins,let,in,predicates,tactic,heuristic,macros,reuse},
  morekeywords=[2]{simplify,solve,case,next,qed,by,sorry,contradiction,induction},
  morekeywords=[3]{All,Ex},
  sensitive=true,
  morecomment=[l]{//},
  morecomment=[s]{/*}{*/},
  morestring=[b]',
  literate=%
    {▶}{{\ensuremath{\blacktriangleright}}}1
    {₀}{{\textsubscript{0}}}1 {₁}{{\textsubscript{1}}}1
    {₂}{{\textsubscript{2}}}1 {₃}{{\textsubscript{3}}}1
    {₄}{{\textsubscript{4}}}1 {₅}{{\textsubscript{5}}}1
    {₆}{{\textsubscript{6}}}1 {₇}{{\textsubscript{7}}}1
    {₈}{{\textsubscript{8}}}1 {₉}{{\textsubscript{9}}}1,
}
\lstdefinestyle{spthy}{
  language=spthy,
  basicstyle=\ttfamily\footnotesize,
  keywordstyle=[1]\color{ckeyword}\bfseries,
  keywordstyle=[2]\color{pblue}\bfseries,
  keywordstyle=[3]\color{pgreen},
  commentstyle=\color{ccomment}\itshape,
  stringstyle=\color{pblue},
  showstringspaces=false,
  columns=fullflexible,
  keepspaces=true,
  extendedchars=true,
  escapeinside={(*@}{@*)},
  numberstyle=\tiny\color{pgrey},
  stepnumber=1,
  numbersep=8pt,
}

\lstdefinelanguage{qlang}{
  morekeywords=[1]{frontier,nodes,tasks,notes,checkpoints,methods},% sources
  morekeywords=[2]{where,select,reject,get,sort-by,first,last,skip,flatten,
    length,group-by,count,uniq},% verbs
  morekeywords=[3]{and,or,not,in},% connectives
  morekeywords=[4]{do},% CLI wrapper
  alsoletter={-},
  sensitive=true,
  morestring=[b]",
}
\lstdefinestyle{qlang}{
  language=qlang,
  basicstyle=\ttfamily,
  keywordstyle=[1]\color{pblue}\bfseries,
  keywordstyle=[2]\color{ckeyword}\bfseries,
  keywordstyle=[3]\color{pgreen},
  keywordstyle=[4]\color{green!70!black}\bfseries,
  stringstyle=\color{pred},
  showstringspaces=false,
  columns=fullflexible,
  keepspaces=true,
}
\newcommand{\qin}[1]{\lstinline[style=qlang]{#1}}

\lstdefinelanguage{canopy}{
  morekeywords=[1]{canopy},% prefix
  morekeywords=[2]{start,status,stop,show,diff,script,q,sources,submit,do,
    submit-auto,list-auto,kill-auto,replay,query-task,tasks,events,wait-event,
    drain,reset,note,checkpoint,rollback,claim,release,release-all,claims,
    set-guess,check,save},% subcommands
  morekeywords=[3]{-l,-p,--workers,--fresh,--json,--raw,--all,--case,
    --limit,--timeout,--oracle,--dry-run,--node,--agent,raw,refined},% flags and modes
  morekeywords=[4]{frontier,nodes,notes,checkpoints,recipes,methods,select},% query sources
  morekeywords=[5]{where,reject,get,sort-by,first,last,skip,flatten,
    length,group-by,count,uniq,uniq-by},% query verbs
  morekeywords=[6]{and,or,not,in},% connectives
  alsoletter={-},
  sensitive=true,
  morecomment=[l]{\#},
  morestring=[b]",
}
\lstdefinestyle{canopy}{
  language=canopy,
  basicstyle=\ttfamily\footnotesize,
  keywordstyle=[1]\color{pblue},
  keywordstyle=[2]\bfseries,
  keywordstyle=[3]{},
  keywordstyle=[4]\bfseries,
  keywordstyle=[5]\bfseries,
  keywordstyle=[6]{},
  commentstyle=\color{pgrey},
  stringstyle={},
  showstringspaces=false,
  columns=fullflexible,
  keepspaces=true,
  numberstyle=\tiny\color{pgrey},
  numbersep=8pt,
}
\definecolor{archCommand}{rgb}{0.2,0.7,0.25}
\definecolor{archQuery}{rgb}{0.2,0.2,1}
\lstdefinestyle{canopy-arch}{
  style=canopy,
  keywordstyle=[1]\color{archCommand}\bfseries,
  keywordstyle=[2]\color{archCommand}\bfseries,
  keywordstyle=[4]\color{archQuery}\bfseries,
  keywordstyle=[5]\color{archQuery}\bfseries,
  commentstyle=\color{pgrey}\bfseries,
}
\lstnewenvironment{canopy}[1][]{\lstset{style=canopy,numbers=left,xleftmargin=1em,#1}}{}

\tikzset{
  garrow/.style={{Straight Barb[length=2pt]}-{Straight Barb[length=2pt]},
                 line width=0.6pt},
}
\DeclareRobustCommand{\gvarrow}{\tikz[baseline=0pt]{\draw[garrow] (0,-0.2ex) -- (0,1.7ex);}}
\DeclareRobustCommand{\gharrow}{\tikz[baseline=-0.5ex]{\draw[garrow] (0,0) -- (1.9ex,0);}}

%% file: chapters/0-abstract.tex
Symbolic protocol verification is undecidable in general.
Therefore, even with automated verifiers such as \tamarin,
hard proofs still require experts to provide proof guidance,
\ie, search heuristics and helper lemmas,
whenever automated proof search stalls.

We present \tool, an agentic system that enables coding agents
to automate verification in \tamarin.
Given a protocol model and a target property,
\tool automatically produces a machine-checked proof,
covering source lemma construction, helper lemma discovery, and proof search.
Our key insight is to turn \tamarin's interactive mode from a debugging aid
into the primary means of completing proofs, \ie, to use \tamarin as an
interactive theorem prover driven by an agent.
To this end, \tool provides (1) an agent-native interface that exposes the
proof state as structured data and lets the agent retrieve proof context and
apply proof tactics through a compact query language, and (2) an asynchronous
coordinator that executes independent proof actions concurrently and safely,
overlapping the agent's reasoning with \tamarin's backend computation.

We evaluate \tool on a comprehensive set 
of 22 protocol models and 141
target properties,
including state-of-the-art, challenging ones
such as
5G AKA, 5G Handover, SPDM, WPA2, and 
Apple's iMessage PQ3.
\tool verifies all 141 target properties 
in a total of 41.2 hours,
whereas verifying the most challenging protocols historically required weeks to months of expert effort.
To the best of our knowledge,
no prior approach has demonstrated
automation of the full proof process
for security protocols of comparable complexity.
\tool also offers insight into how challenging
\tamarin proofs are developed.
Building on this understanding, we organize recurring helper-lemma patterns into a taxonomy
and use a case study
to trace the reasoning behind a challenging proof.

%% file: chapters/1-intro.tex
\section{Introduction}
\label{sec:intro}

\noindent
Security protocols protect daily messaging, communication, and payments from attacks,
thus their correctness is paramount and must be verified.
\tamarin~\cite{Tamarin} is a state-of-the-art symbolic protocol verifier
widely used for verifying security protocols.
\tamarin combines \textit{automated} and \textit{interactive} proof modes.
Given a formal model of a security protocol and a target property, the automated proof mode
uses symbolic constraint solving to search for a proof or a counterexample.
However, as symbolic verification is undecidable in general, the automated mode is not guaranteed to succeed.
When the automated mode stalls, 
users need to debug the proof state
using the interactive proof mode:
users use \tamarin's graphical user interface (GUI) to inspect how proof state changes 
after applying each fine-grained proof step,
and then provide proof guidance for the next round of automated proof search.
Proof guidance takes different forms, including \textit{search heuristics} that steer the solver
toward promising proof paths and \textit{helper lemmas} that establish intermediate properties.

Providing proof guidance requires substantial expertise,
which essentially hinders scaling up \tamarin usage 
to complex protocols.
To diagnose a stalled proof search, users must interpret
intermediate proof states
encoded by the low-level constraint formulas\cite{schmidt2012automated},
and determine, for example, whether the solver is looping~\cite{linker2025looping}
or is exploring unpromising branches~\cite{xiong2020smartverif}.
Besides, users need to switch between \tamarin's interactive mode to write helper lemmas
and automated mode to run proof search iteratively, as adding a new lemma might require the user
to update the proof search heuristics.
As a result, completing complex proofs can require several
person-weeks or even person-months of manual effort%
~\cite{Verify5GAuth, VerifyTLS13,VeirfySPDM,VerifyWPA2, VerifiyiMessage}.
As the \tamarin developers noted~\cite{tamarin2025book},
``\emph{it requires experimentation and
experience using Tamarin to gain intuition}'',
and ``\emph{there is no easy way to automate this process}''.
Existing work has sought to automate 
individual tasks in the verification
workflow, such as
learning proof search strategies%
~\cite{xiong2020smartverif,cosler2026RLAgent}
and synthesizing specific types of helper lemmas%
~\cite{cortier2022sources,linker2025looping}.
However, automating the full \tamarin proof workflow, including interleaved
helper lemma discovery and proof search,
remains an open challenge.

Recent advances in using coding agents to verify software in interactive theorem provers
(e.g., in Rocq and Lean)~\cite{AnthropicRISC-V,AutoRocq,liu2026numina}
have demonstrated coding agents' ability to construct formal proofs.
It is therefore natural to ask whether a coding agent could also take on the interactive role 
currently played by human experts to automate security protocol verification.

Our key \textit{insight} is to turn \tamarin's interactive mode from a debugging aid
into the primary means of completing proofs, \ie, to use \tamarin as an
interactive theorem prover driven by an agent.
Although human experts typically use the interactive mode only for debugging and rely on the automated mode to
finish proofs, agents can leverage the interactive mode's fine-grained proof steps to get quick feedback and adjust
their proof strategy flexibly, instead of waiting for the long proof search in automated mode.

\para{Challenges}
However, there are three challenges we need to address to let coding agents drive security protocol verification.
First, \tamarin's existing user interfaces do not provide sufficient \textit{observability} for agents to guide the proof.
\tamarin offers two interfaces, a CLI for automated mode and a web GUI for
interactive mode.
The CLI hides intermediate proof states and returns only upon termination.
This prevents the agents from using the interactive mode of Tamarin as a whole.
The GUI renders the proof context as graphical elements in a browser for human experts to debug the proof.
The agents therefore have to waste their capacity on parsing graphical elements and localizing 
the needed context rather than reasoning about the proof itself.
This burden on observability results in frequent failures when verifying complex protocols.

Second, \tamarin assumes sequential interaction with human users,
who wait for \tamarin's proof results
before applying the next tactic. This workflow directly limits
the \textit{efficiency} of agentic verification.
\tamarin advances proofs in fine-grained steps,
and a complex proof can take thousands of them.
Sequentially executing each step takes a long time and wastes the parallelism opportunities on security protocol 
verification: different from human thinking process, an agent may work on several branches and try several
strategies in parallel. While promising, unleashing the benefit of parallelism requires careful design,
as conflicts between concurrent actions on the proof state must be detected and reconciled rather than applied blindly.

Third, \tamarin proofs done in interactive mode are hard to \textit{reproduce}.
Different from automated mode which conducts proof search using a script with all the necessary
lemmas and search heuristics, proofs in interactive mode are done by users clicking GUI buttons to apply tactics.
Indeed, \tamarin proofs in interactive mode are known to be hard to reproduce~\cite{tamarin2025book},
and even some proofs are reported as not reproducible automatically~\cite{ADEM,VerifiyiMessage}.
Since we use the interactive mode as the agent's primary means of completing proofs,
we need to find a way to persist and replay operations to the proof state in interactive mode
to reliably reproduce and therefore understand agent-generated proofs.

\para{Contributions}
We present \tool,
the first agentic system that fully automates the end-to-end \tamarin proof process.
Given a formal model of the protocol and a target property in \tamarin, \tool
inspects the proof state, generates all the needed lemmas
and proof search heuristics to advance the
proof until \tamarin produces a complete, machine-checked proof or
finds a counterexample.

The design principle of \tool is to enable automatic, efficient, and reproducible verification
for real-world, state-of-the-art security protocols.
To address the observability challenge, 
\tool provides an agent-native
interface for agents to query and update \tamarin proof state.
The core of the interface is an expressive \lang
that exposes the proof state in a controllable manner ~\cite{chang1971admissible}.
The language allows compact, declarative queries that filter, project,
and relate proof objects.
For example, a \textit{selective} query returns only the facts a decision needs,
\eg, which leaves of a proof tree are still open,
so the agent need not extract them from a large proof script.
An \textit{aggregate} query collects information
from many nodes of the proof tree at once,
rather than node by node through GUI clicks.
The aggregation query also enables applying multiple proof tactics on multiple nodes in parallel.

To improve efficiency, \tool places a central
coordinator between the agent and the \tamarin backend,
decoupling agent reasoning from backend execution
and 
advancing multiple proof steps concurrently.
Each proof tactic the agent applies becomes a task,
and workers compute independent tasks in parallel.
A single commit thread installs each result
only if it is still consistent with the current proof tree,
so concurrent steps never corrupt the proof state.
The coordinator employs two optimizations.
First, it allows the agent to take a macro step to apply a validated proof pattern
to multiple proof subtrees that share similar structures at the same time.
Second, it performs speculative execution that lets idle workers precompute the agent's likely next
steps, so a matching step later costs no backend call.

For reproducibility, \tool provides a proof journal to record and reproduce proofs
the agent generated in interactive mode.
Each time the coordinator commits a write to the {proof tree},
it appends a record to the proof journal. The record includes
the node expanded by the write, the proof method applied,
and the cases produced by the write.
Because a single commit thread serializes all commits,
the proof journal deterministically reproduces the proof.

\para{Key results}
We evaluate \tool across a comprehensive set
of security protocols,
covering 22 protocols and 141 properties.
\tool fully automatically completes all the proofs 
in this benchmark,
including those of
state-of-the-art challenging protocols.
For example, it completes all the proofs of
Apple's iMessage PQ3~\cite{VerifiyiMessage} in 8\,h\,29\,m,
whereas its authors estimate spending
around 2.5 person-months on the original proof.
\tool automates the entire proof process, including constructing source lemmas,
discovering helper lemmas, and guiding proof search using heuristics.
Compared with vanilla Claude Code driven by the
same frontier model (Opus 5.5~\cite{anthropic2026opus55}),
\tool completes the proofs of 9 more protocols
and 20 more properties,
including SPDM, iMessage PQ3, WPA2, and two 5G handover protocols,
and reduces total
proof time by 45.9\% (76.2\,h to 41.2\,h)
and cost by 74.8\% (\$2253 to \$569).

\tool also achieves better performance compared to state-of-the-art techniques
that only automate part of \tamarin's proof process, 
\eg, constructing source lemma only or proof search only.
For example, compared with the AlphaZero-style reinforcement learning technique
that automates proof search (given all necessary lemmas)~\cite{cosler2026RLAgent},
\tool is 6.3$\times$ to 165$\times$ faster on complex protocols
and proves more lemmas (210 vs.\ 175).
Our ablation study separates the contributions of
our two key designs.
The interface reduces the agent's burden of interacting with \tamarin,
substantially reducing the number of tool calls 
and the context size of each LLM call
(median latency -45.3\%, cost -65.1\%).
The coordinator better uses computation resources,
exploiting the parallelism across the open proof-tree leaves
(median latency -20.1\%, cost -20.6\%).

Beyond producing proofs, \tool lets us study how hard proofs
come together.
Its traces record not only the final proof but every helper lemma and
heuristic tried along the way, so we can see how the useful ones were found.
From these traces we identify a taxonomy of security protocol helper lemmas.
Across a wide range of real-world protocols, the helper lemmas
consistently fall into a few families, which suggests that helper lemma
discovery is a highly structured process.
A representative case study further shows how \tool helps analyze
such proofs in practice.

As LLMs and agents rapidly advance, we envision a future
in which protocol designers routinely incorporate \tool
into their development workflow.
Freed from the manual proof burden, designers can focus on
faithful protocol models that precisely mirror real-world environments.

\para{Summary}
Our main contributions are outlined below:
\begin{itemize}
    \item
    \tool, an agentic framework that automates the complete proof process for security protocols in \tamarin.
    \item
    Comprehensive evaluations of \tool
    on challenging proofs from state-of-the-art security protocols.
    \item 
    A taxonomy of helper lemmas and a representative case study drawn from \tool-generated proofs.
\end{itemize}

%% file: chapters/2-background.tex
\section{Modeling and Proving in \tamarin}
\label{sec:tamarin}

\noindent
We use the classic minimal 
loop protocol~\cite{tamarin_prover_repo,linker2025looping,tamarin2025book}
in \autoref{fig:running-example} 
as a running example to illustrate
how a protocol is modeled
and verified in \tamarin. 
The protocol abstracts the lifecycle of a protocol
resource \texttt{A}, identified by a fresh value \texttt{x}.
We may think of \texttt{A(x)} as an active session whose identifier is
\texttt{x}. The rules then specify that the resource
(1) is initially absent, (2) becomes active, (3) may remain active through
repeated operations, and (4) is eventually terminated.

\input{figures/fig1-running-example}

\para{Modeling the protocol}
In \tamarin, a protocol is modeled as a transition system 
whose state $S$ is a
multiset of \emph{facts}.
Its transitions are specified by \emph{multiset rewriting (MSR)
rules}, typically written as \tcode{[Pre] --[Act]-> [Con]}. Here,
\tcode{Pre} (premises) lists the facts required for the rule to apply, while
\tcode{Con} (conclusions) lists the facts it produces. The action facts in
\tcode{Act}
label the transition, but
do not affect the state update.
Facts appearing in \tcode{Pre} and \tcode{Con} are \emph{linear} by default. Each
instance of a linear fact can be consumed at most once.
For example, a linear fact can model a one-time token, which is consumed upon use.
A \emph{persistent} fact, written with the prefix \tcode{!}, is not consumed and can therefore be reused
indefinitely. For example, a long-term key is commonly represented by a
persistent fact such as \tcode{!Ltk}.

The semantics of the transition system is defined by the labeled transition relations.
A transition applies a \emph{ground} instance of an MSR rule $r$, consuming the linear
facts in its premise from the current state $S$ and adding its conclusions to
obtain a new state $S'$.
In \autoref{fig:running-example}, rule \tcode{Start} consumes the built-in freshness
fact \tcode{Fr(x)}, emits \tcode{Start(x)}, and produces \tcode{A(x)}. Rule
\tcode{Loop} consumes and reproduces \tcode{A(x)}, allowing the resource to
remain active, whereas \tcode{Stop} consumes \tcode{A(x)} without reproducing
it, thereby terminating the resource. Other built-in facts include
\tcode{Out}, \tcode{In}, and \tcode{K}, which represent messages sent to the
public network, messages received from it, and adversary knowledge,
respectively.

\para{Executions and traces}
A sequence of transitions forms an \emph{execution},
while the corresponding sequence of labels forms a \emph{trace}.
For example, suppose the system starts from the empty multiset $\emptyset$
and generates a single fresh nonce $x$ with \tcode{Fr(x)}. One possible execution is:

\[
\scalebox{0.9}{$
\begin{aligned}
\emptyset
&\xlongrightarrow{\emptyset} \{\text{\tcode{Fr(x)}}\}
\xrightarrow{\text{\tcode{\{Start(x)\}}}} \{\text{\tcode{A(x)}}\}
\xrightarrow{\text{\tcode{\{Loop(x)\}}}} \{\text{\tcode{A(x)}}\} \\
&\xrightarrow{\text{\tcode{\{Loop(x)\}}}} \{\text{\tcode{A(x)}}\}
\xrightarrow{\text{\tcode{\{Stop(x)\}}}} \emptyset.
\end{aligned}
$}
\]

\noindent
A trace records only the observable action facts along an execution, 
omitting intermediate states and empty labels. Thus, the execution above yields the trace:

{\small
\[
\left\langle
\text{\tcode{\{Start(x)\}}}, 
\text{\tcode{\{Loop(x)\}}}, 
\text{\tcode{\{Loop(x)\}}}, 
\text{\tcode{\{Stop(x)\}}}
\right\rangle.
\]
}

\noindent
Here, \tcode{Loop(x)} may occur arbitrarily many times because it
consumes and recreates \tcode{A(x)}. In contrast, \tcode{Stop(x)} consumes
\tcode{A(x)} without recreating it, thereby terminating the execution.

\para{Property specification}
Security properties are specified as \emph{trace formulas}, 
\ie, 
guarded first-order formulas over action facts and timepoints.
An atomic proposition
\tcode{Act(x)@i} states that the action fact
\tcode{Act(x)} occurs at timepoint \tcode{\#i} in the trace.
Timepoint variables are prefixed with \tcode{\#} when quantified,
and can be ordered using \tcode{<} and \code{=}
to express the temporal order.

The lemma \tcode{Start\_before\_Stop} in \autoref{fig:running-example} states that in every
trace, if a \tcode{Stop(x)} event occurs at timepoint \tcode{\#j} (\tcode{Stop(x)@j}), then a
\tcode{Start(x)} event for the same \tcode{x} must occur at some earlier
timepoint \tcode{\#i} (\tcode{Start(x)@i \& \#i < \#j}).
This means a session can only be closed if it has been established before.

\para{Source lemmas and helper lemmas}
Before proving a target property, the first step is precomputation,
where \tamarin determines the \emph{raw sources} of each rule premise,
\ie, the rules that could produce it.
If it cannot determine where a premise comes from,
it reports a \emph{partial deconstruction},
which may prevent the proof search from terminating.
A \emph{source lemma}, annotated with \tcode{sources},
removes the partial deconstruction
by stating the possible origins explicitly.

A \emph{helper lemma}, annotated with \tcode{reuse},
states an intermediate property 
that the target lemma depends on.
Once proved, 
it becomes an assumption in the
proofs of the lemmas that follow it.
Helper lemmas are usually 
needed when the proof search for the target lemma
cannot derive this property on its own.
The running example needs no source lemma,
but it does need one helper lemma, as we show next.

\para{Proving the target property}
Despite the simplicity of the protocol model in \autoref{fig:running-example},
\tamarin fails to automatically prove the target property \tcode{Start\_before\_Stop}.
Because \tamarin performs backward search, the search repeatedly
encounters the cycle induced by rule \tcode{Loop}, which consumes
\tcode{A(x)} and reproduces it.
After inspecting the dependency graph in the GUI and identifying this cycle,
users need to introduce a helper lemma \tcode{Start\_before\_Loop}, annotated with
\tcode{reuse},
to capture the required intermediate invariant:

\begin{lstlisting}[style=spthy]
lemma Start_before_Loop [reuse]:
  "All x #j. Loop(x)@j ==> (Ex #i. Start(x)@i & #i<#j)"
\end{lstlisting}

\noindent
The lemma states that in every trace,
if a \tcode{Loop(x)} event occurs at timepoint \tcode{\#j},
a \tcode{Start(x)} event
must occur at some earlier timepoint \tcode{\#i},
\ie, a session \tcode{A(x)} can remain active only
if it has been established before.
Its \tcode{reuse} annotation makes it an assumption in subsequent proofs.
The search for \tcode{Start\_before\_Stop}
then closes the \tcode{Loop} case by contradiction
using the earlier \tcode{Start(x)} from the lemma,
instead of getting stuck in the loop.

However, automated proof search still fails to prove the helper lemma.
By default, the built-in heuristic prioritizes the \tcode{simplify} proof method,
whereas proving this helper lemma requires trace induction.
Users therefore need to provide the simple guidance \tcode{use\_induction}
to make trace induction the first proof step.
Once the helper lemma is proved and added to the proof context,
\tamarin can finish the proof for \tcode{Start\_before\_Stop}.
Beyond such annotations, \tamarin supports two ways to specify
user-defined heuristics:
(1) external \emph{oracles} and
(2) internal \emph{tactic} blocks.
Both of them take the applicable proof methods
and determine the order in which they are applied.
An oracle is a standalone script that \tamarin invokes during proof search,
whereas a tactic block is written in the theory file
and ranks the methods using prioritization or
de-prioritization rules.

%% file: figures/fig1-running-example.tex
\begin{figure}[h!]
\begin{lstlisting}[numbers=left,style=spthy,xleftmargin=1em]
rule Start: [ Fr(x) ] --[ Start(x) ]-> [ A(x) ]
rule Loop:  [ A(x) ]  --[ Loop(x)  ]-> [ A(x) ]
rule Stop:  [ A(x) ]  --[ Stop(x)  ]-> [ ]

lemma Start_before_Stop:
  "All x #j. Stop(x)@j ==> (Ex #i. Start(x)@i & #i<#j)"
\end{lstlisting}
\caption{\textbf{A running example of a \tamarin specification}, including
the protocol model written as rules and the target property written as a lemma.}
\label{fig:running-example}
\end{figure}

%% file: chapters/3-canopy.tex
\section{\tool}
\label{sec:canopy}

\input{figures/fig2-canopy-architecture}

\noindent
\tool is an agentic framework for security protocol verification.
\tool enables automatic, efficient, and reproducible
verification using three key components
as shown in \autoref{fig:architecture}.
\bnum{1} Interface \S\ref{sec:interface}:
Agents interact with \tool
through an agent-native interface, which provides
a compact language for retrieving and mutating proof state,
such as applying proof tactics or rolling back to an earlier state.
\bnum{2} Coordinator \S\ref{sec:coordinator}:
The coordinator schedules and executes agents' commands to mutate the proof state
concurrently for efficiency, and it addresses conflicts using an optimistic concurrency control algorithm.
\bnum{3} Proof journal \S\ref{sec:journal}:
During the proof process, \tool maintains
a proof journal that records
every change committed to the proof state,
providing a serialized history to reproduce the proof.

\para{Example workflow}
We illustrate how a coding agent uses \tool to prove the running example
presented in \autoref{fig:running-example}.
The proof state is represented as a tree in \tool.
The agent repeats a simple loop: it lists the open leaves with
\tcode{canopy q frontier}, lists the proof methods available at
leaf \tcode{n0} with
\tcode{canopy q methods n0}, and applies the first of them with
\tcode{canopy submit n0 0}.
Here, \tcode{n0} is a node identifier reported by the first query, and
\tcode{0} is the method's index in the output of the second.
When the \tcode{Loop} case keeps reopening the same goal, the agent recognizes
the cycle, adds the helper lemma \tcode{Start\_before\_Loop}, and proves it by
induction in a new session started with \tcode{canopy start}.
It then restarts on the target, where the helper closes the \tcode{Loop} case,
and confirms the proof with \tcode{canopy check}.

\subsection{\tool Interface}
\label{sec:interface}

\noindent
An agent-native interface for \tamarin-style verification should satisfy two requirements:
First, it should provide consistent, 
incremental control over the proof state,
allowing agents to retain an evolving proof session across tool calls, act on a
particular open goal, and continue from the resulting state.
Second, it should expose the proof state 
as structured data that enables efficient, fine-grained
proof state retrieval and update.
Neither of \tamarin's existing interfaces meets both requirements.
The CLI exposes only the final result,
hiding intermediate proof states and providing no control over individual goals.
The GUI allows step-by-step interaction,
but it only exposes the proof state through graphical elements designed for humans.
Agents therefore have to waste their capacity on parsing graphical elements and localizing 
the needed context rather than reasoning about the proof itself.

The \tool interface is a read--eval--print loop (REPL) for \tamarin,
which meets both requirements.
It accepts the request the agent emits (\emph{read}), 
executes it (\emph{eval}), \eg, reading proof context or applying a tactic,
displays the result through the CLI (\emph{print}),
and then waits for the next input (\emph{loop}).

The \tool interface provides consistent, incremental control
over the proof state
by operating on a stateful proof session maintained
outside the \tamarin server.
Inspired by~\cite{cosler2026RLAgent}, 
which drives \tamarin through stateless REST APIs,
\tool's coordinator (\S\ref{sec:coordinator})
maintains and persists each session.
Control is therefore \emph{consistent}:
each proof object, such as a proof tree node, keeps the same identifier across commands.
It is also incremental: each command builds on the current proof state.

\tool interface allows agents to efficiently inspect and mutate the proof state
by representing the proof as a tree.
Each node of the tree represents either a proof state or a proof method.
The child nodes of a proof state node are the candidate proof methods
available for this state, and the child nodes of a proof method node
are successor proof states produced by applying this proof method.
\tool then provides an interaction language over the proof tree for coding agents;
agents interact with the proof tree using commands in this interaction language.

\input{figures/fig3-query-grammar}

\para{Interaction language}
\autoref{fig:query-grammar}
shows the syntax of our interaction language, {whose queries $q$ are Nushell-style~\cite{nushell,nushell_book}
declarative pipelines} over proof objects.
A proof tree offers two complementary
views of the proof state.
(1) A global view records the overall proof state,
\eg, which leaves are still open and how many
branches are already solved.
(2) A local view
provides the information needed to choose the next step
at one node, including its
current goals, candidate methods,
dependency graph, and reusable lemmas.
We therefore provide two kinds
of sources $s$, one for each view.
\tcode{nodes} represents the OR nodes
in the proof tree, and
\shin{frontier} restricts them to the open leaves.
Their schema records
per-node information 
such as the node's
unique identifier \tcode{id} 
and its branch,
so queries over all rows answer global questions.
In contrast, \tcode{methods}~{\small\textit{id}}
exposes local information, namely the candidate proof methods
of node \textit{id} with their labels and indices.
In addition, the inspection command
\tcode{show}~{\small\textit{id}} renders the full
proof context
of node \textit{id} (\eg, its dependency graph
and reusable lemmas).
Besides proof objects, 
the \lang also exposes
the state managed by the coordinator
(\S\ref{sec:coordinator}), \eg,
\tcode{notes} holds strategy notes left by agents,
and \tcode{checkpoints} lists saved proof states.

 Each source produces rows that share a declared schema,
and a query passes these rows through a pipeline of operators~$o$,
each consuming the output of the previous one.
The operators are standard table operations.
\tcode{where}~$\varphi$ keeps the rows that satisfy the predicate~$\varphi$,
\tcode{select}~$\overline{c}$ keeps only the columns~$\overline{c}$,
and the remaining operators sort, truncate, and aggregate rows.
Some questions require navigating from a node to the objects nested inside it,
\eg, which open leaves offer a candidate method whose label matches a pattern.
For such questions,
\tcode{get}~$c$ extracts a nested column, 
such as the candidate methods of each leaf,
and \tcode{flatten} expands it into one row per element.
Each method row records the \tcode{id} of its node,
so the flattened rows remain tied to the proof tree.

\para{Query Expressiveness}
Suppose the agent wants to apply a method matching a pattern \texttt{pat}
at every open leaf that offers one.
It needs each such leaf's \tcode{id} and the method's index~\tcode{i},
which it obtains with one query:
\begin{canopy}[numbers=none]
canopy q 'frontier | get methods | flatten
          | where label =~ "pat" | select id index'
\end{canopy}
It starts from the open leaves,
expands each leaf into its candidate methods, keeps the matching ones,
and returns the (\tcode{id}, \tcode{i}).
Without the \lang, the agent would write a shell script instead.
It greps the rendered proof script for \tcode{sorry} entries to find the open leaves,
loops over them to list the methods of each leaf,
and greps the output again for the pattern.
\autoref{tab:query-recipes} 
further gives representative queries for common proof
inspection tasks.

\input{tables/tab1-query-recipes}

\para{Write requests}
Our interaction language uses actions $a$
to issue mutation requests,
such as applying proof methods and rollback
proof state.
The basic command for 
advancing proof is \tcode{submit},
which takes a list of pairs (\tcode{id}, \tcode{index});
the list of requests can be executed concurrently by the coordinator (\S\ref{sec:coordinator}).
We also introduce \tcode{do}-notation for atomic query
and write request, \ie, the query and write requests are performed
in one transaction atomically.

\para{Query engine}
Each query goes through three stages.
The engine first parses it into an AST,
then plans it by checking the source, operators, and columns against the catalog,
so a malformed query fails before it touches the proof tree.
Only then is the query evaluated, 
and evaluation is lazy:
rows are lightweight views over proof objects,
and a column is computed only when some operator 
actually reads it.
Costly subtree statistics are computed once in a single bottom-up pass
and reused until the tree changes.
Because evaluation runs under the tree lock,
every query reads a consistent proof state,
even while new proof steps are
committed concurrently.

\subsection{\texorpdfstring{{Asynchronous Coordinator}}{Asynchronous Coordinator}}
\label{sec:coordinator}

\noindent
For efficiency, \tool uses an asynchronous coordinator between the agents
and the \tamarin backend.
Different from human experts who interact with \tamarin in a sequential way
by waiting for \tamarin's proof results before applying the next tactic,
agents can work on several branches and try several
strategies in parallel.
The coordinator thus decouples agent reasoning from backend execution
and advances multiple proof steps concurrently.
The coordinator works as a long-lived session that owns the authoritative, shared proof state and
mediates every agent's change to the proof state.

The coordinator allows agents to run expensive proof steps asynchronously,
overlapping agents' reasoning with the backend computation that executes proof steps.
Concretely, agents submit asynchronous tasks to the coordinator.
Each task is a request to apply a selected proof method to a target proof state.
The coordinator then records and returns a task handle immediately, which the agent can use 
to inspect its task status and later collect its result.

A task has two phases: computation and commit.
During computation, the coordinator snapshots the live proof states and invokes
the \tamarin backend to run the proof step, without modifying the shared proof state.
Once the computation completes, the task
gets committed, where snapshots get validated and results get installed
in the shared proof state.

Once a task is committed, the coordinator emits an event to notify the agent. Since
tasks may finish at any time, the coordinator does not interrupt an agent while it is reasoning. Instead,
events are appended to a log, and agents explicitly poll the log when
they need the results. 

The coordinator uses a scheduler to perform computation concurrently
  and commit the outcomes sequentially due to the asymmetric
  cost of the backend computation and commit phase. Specifically, task execution is dominated by
  computationally expensive calls to the \tamarin backend, whereas committing a completed result is cheap:
  it only needs to mutate the proof tree.
  Concurrent computation is implemented with a
  bounded worker pool that runs submitted tasks in parallel. These completed results land on 
  a shared commit queue, and exactly one commit thread drains the queue and mutates the proof tree sequentially.

\begin{algorithm}[t]
\caption{Optimistic commit.}
\label{algo:commit-cases}
\algrenewcommand\algorithmicrequire{\textbf{Input:}}
\algrenewcommand\algorithmicensure{\textbf{Output:}}
\algrenewcommand\algorithmicindent{1em}
\begin{algorithmic}[1]
\Require {proof tree} $G$ and target node $v$
\Require snapshot $(p, s)$: path and system token of $v$
\Require method witness $(i, m)$: method $m$ at index $i$
\Require cases $C$ returned by the worker
\Ensure \textsc{True} iff the result is committed
\Procedure{Commit}{$G, v, (p, s), (i, m), C$}
    \State $n \gets \Call{FindNode}{G, v}$
    \If{$n = \bot$ \textbf{or} $(n.\mathit{path}, n.\mathit{token}) \neq (p, s)$}
        \State \Return \textsc{False} \Comment{stale node}
    \EndIf
    \If{\textbf{not} \Call{IsOpenLeaf}{$n$}}
        \State \Return \textsc{False} \Comment{already expanded}
    \EndIf
    \If{$n.\mathit{methods}[i] \neq m$}
        \State \Return \textsc{False} \Comment{stale method}
    \EndIf
    \State $\mathit{children} \gets \emptyset$
    \ForAll{$(\mathit{name}, \mathit{sys}) \in C$}
        \State $\mathit{children}[\mathit{name}] \gets \Call{NewNode}{\mathit{sys}, p, \mathit{name}, n}$
    \EndFor
    \State $n.\mathit{applied} \gets m$
    \State $n.\mathit{children} \gets \mathit{children}$
    \State \Return \textsc{True}
\EndProcedure
\end{algorithmic}
\end{algorithm}

\para{Concurrency control}
Since tasks are computed concurrently and each task might read and mutate the shared proof state,
an important question is whether it is safe to commit a task after its computation is done.
For example, a committed task might have mutated the proof state, 
causing a conflict with another task
that is still being computed.

\tool's coordinator performs optimistic concurrency control.
Concretely, each task holds a commit contract captured at submission time, which records the
  target node, the selected proof method, and a version of the relevant proof tree state. Workers compute
  against this immutable snapshot and return only a candidate update instead of writing directly to the
  authoritative, shared proof tree, so long-running backend calls cannot directly race with each other.
  When a result reaches the commit queue, the coordinator validates the contract against the current state
  with \autoref{algo:commit-cases}, which ensures the target node exists, is open, and matches the version
  observed when the task was submitted.

\para{Macro step}
\tool's coordinator allows agents to perform a macro step for efficiency.
A macro step (\tcode{submit-auto}) is a step that applies a proof pattern, including a sequence of proof methods,
to selected proof subtrees in batch.
The insight is that once the agent has closed one case, the same sequence of
proof methods can often close structurally similar sibling cases.
In this way, the coordinator keeps the workers busy on the parts of the proof tree the agent
already understands, while the agent focuses its reasoning on other parts of the proof tree.

\para{Speculative proof-step execution}
\tool's coordinator uses speculative proof-step execution to further reduce latency.
Concretely, idle workers speculatively precompute the steps the agent is likely
to take next and cache the results in a shadow proof tree. Later, when the agent submits a
matching task, the cached result is installed directly into the shared proof tree,
avoiding an expensive \tamarin backend call. Speculation is cheap by construction: it runs only on
workers the agent is not using, and it never decides which proof step is applied, so a
misprediction wastes only cycles that would otherwise go unused. 
Speculation is guided by agent-defined policies, 
and when the hit rate is low, the
coordinator posts an advisory event to the event 
log so that the agent can revise its policy.

\subsection{Proof Journal}
\label{sec:journal}
\noindent
{Interactive proof construction in \tamarin requires users to
repeatedly inspect proof states and choose proof methods. Although
\tamarin supports saving the resulting proof, it does not record
the intermediate steps taken during proof construction. In \tool,}
re-running the agent's commands does not necessarily reproduce its proof.
A \tcode{do} pipeline, a driver program,
or speculative execution 
chooses its steps from the live proof tree,
so the same commands can build a different tree when run again.

{Therefore, the journal is designed to} 
record effects instead of commands.
Each time the coordinator commits a write,
it appends the case path of the expanded node,
the proof method applied there,
and the resulting cases with their statuses.
Resets and rollbacks are recorded as well.
Because a single thread commits all writes
and \tamarin returns the same cases for the same method on the same proof state,
the journal determines the proof tree exactly,
no matter who chose each step. 
{This allows \tool to
reconstruct and replay the proof without re-running the agent.}

\subsection{Implementation}

\noindent
We implemented \tool, comprising about 8K lines of Python code.
We also extended \tamarin's Haskell backend to expose proof-state information.
\tool's implementation consists of short-lived agent clients,
a long-lived coordinator daemon, and the extended \tamarin backend.
The clients communicate with the coordinator daemon through a Unix-domain socket. 
The coordinator daemon maintains the shared proof tree, worker pool, and commit loop,
and it communicates with the extended \tamarin backend through the proof-state REST APIs first implemented 
by~\cite{cosler2026RLAgent} and extended in this work. This architecture allows proof computation to
continue across different agent turns.

%% file: figures/fig2-canopy-architecture.tex
\begin{figure}
    \centering
    \begin{tikzpicture}
      \node[anchor=south west,inner sep=0] (architecture) at (0,0)
        {\includegraphics[width=0.9\linewidth]{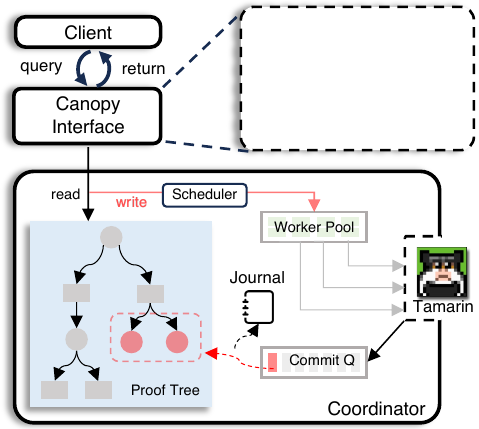}};
      \begin{scope}[x={(architecture.south east)},y={(architecture.north west)}]
        \node[anchor=center,inner sep=0,text width=0.40\linewidth]
          at (0.745,0.817) {%
\begin{lstlisting}[
            style=canopy-arch,numbers=none,
            basicstyle=\ttfamily\fontsize{5.5}{7}\selectfont,
            aboveskip=0pt,belowskip=0pt,xleftmargin=0pt
          ]
# Inspect the open leaves
canopy q 'frontier
          | select id branch'
# Inspect available methods
canopy q 'methods id
          | select index label'
# Apply a proof tactic
canopy submit id index
\end{lstlisting}%
        };
      \end{scope}
    \end{tikzpicture}
    \caption{\textbf{The architecture of \tool}.
    \tool supports multiple agents.
    We show only one agent here for simplicity.}
    \label{fig:architecture}
\end{figure}

%% file: figures/fig3-query-grammar.tex
\begin{figure}[t]
    \centering
    \small
    \newcommand{\kw}[1]{\texttt{#1}}
    \newcommand{\src}[1]{\texttt{#1}}
    \newcommand{\op}[1]{\texttt{#1}}
    \newcommand{\cn}[1]{\texttt{#1}}
    \newcommand{\dokw}{\texttt{do}}
    \newcommand{\sq}{\texttt{\textquotesingle}}
    \newcommand{\pipe}{\;\textbf{\texttt{|}}\;}
    \newcommand{\alt}{\,\mid\,}
    % Light dashed separator between the query rules and the action rules.
    \newcommand{\gsep}{\multicolumn{4}{@{\hspace{3pt}}l@{}}{\tikz[baseline=-3pt]\draw[black!35, dash pattern=on 1.5pt off 1.5pt]
        (0,0) -- (\dimexpr\columnwidth-2\fboxsep-2\fboxrule-9pt\relax,0);}\\}
    \setlength{\fboxsep}{2pt}
    \fbox{\begin{minipage}{\dimexpr\columnwidth-2\fboxsep-2\fboxrule\relax}
    \vspace{2pt}
    \setlength{\tabcolsep}{2pt}
    \renewcommand{\arraystretch}{1.15}
    \begin{tabular}{@{\hspace{3pt}}l c c l@{}}
        Command:    & $\kappa$  & $::=$   & $q \alt \iota \alt a$ \\
        \gsep
        Query:      & $q$       & $::=$   & $s \alt q \pipe o$ \\
        Source:     & $s$       & $::=$   & $\src{nodes} \alt \src{frontier}$ \\
                    &           & $\mid$  & $\src{methods}\ \mathit{id}$ \\
                    &           & $\mid$  & $\src{tasks} \alt \src{notes} \alt \src{checkpoints}$ \\
        Operator:   & $o$       & $::=$   & $\op{where}\ \varphi \alt \op{select}\ \overline{c} \alt \op{get}\ c \alt \op{flatten}$ \\
                    &           & $\mid$  & $\op{sort-by}\ [\kw{-r}]\ c \alt \op{first}\ n \alt \op{count}$ \\
                    &           & $\mid$  & $\op{group-by}\ c$ \\
        Predicate:  & $\varphi$ & $::=$   & $c \odot v \alt c \alt \cn{not}\ \varphi \alt \varphi\ \cn{and}\ \varphi$ \\
        Comparison: & $\odot$   & $::=$   & $\kw{==} \alt \kw{!=} \alt \kw{=\textasciitilde}$ \\
        {Inspect:} & {$\iota$} & $::=$ & {$\kw{show}\ \mathit{id}$} \\
        \gsep
        Action:     & $a$       & $::=$   & $\kw{submit}\ \overline{\mathit{id}\ i} \alt \dokw\ \sq q \pipe \kw{submit}\sq$ \\
                    &           & $\mid$  & $\kw{submit-auto}\ \overline{\mathit{id}}\ f \alt \kw{reset}\ \mathit{id}$ \\
                    &           & $\mid$  & $\kw{checkpoint}\ \mathit{id} \alt \kw{rollback}\ k \alt \kw{note}\ t$ \\
    \end{tabular}
    \vspace{2pt}
    \end{minipage}}
    \caption{\textbf{Syntax of \tool's {\lang}.}
    Queries $q$ and inspections $\iota$ read the proof state, and actions $a$ change the proof state.
    }
    \label{fig:query-grammar}
\end{figure}

%% file: tables/tab1-query-recipes.tex
\begin{table*}[t]
    \centering
    \caption{\textbf{Selected query recipes over the proof tree}
             (\texttt{pat} is a regular expression).}
    \label{tab:query-recipes}
    \footnotesize
    \resizebox{0.98\textwidth}{!}{%
    \begin{tabular}{l l l}
        \toprule
        \textbf{\#} & \textbf{Question} & \textbf{Query} \\
        \midrule
        \textbf{1} & The open frontier at a glance &
        \qin{frontier | select id depth branch status} \\
        \addlinespace[1pt]
        \textbf{2} & Available proof methods on a specific OR node &
        \qin{methods id | select index label subcases} \\
        \addlinespace[1pt]
        \textbf{3} & Open leaves under one case family &
        \qin{frontier | where branch =~ "pat" | select id branch} \\
        \addlinespace[1pt]
        \textbf{4} & How was each settled leaf closed? &
        \qin{nodes | where kind == leaf and not open | select id branch applied_path} \\
        \addlinespace[1pt]
        \textbf{5} & Open leaves with a method matching \texttt{pat}? &
        \qin{frontier | get methods | flatten | where label =~ "pat" | select id index} \\
        \addlinespace[1pt]
        \textbf{6} & The largest unsolved subtrees &
        \qin{nodes | sort-by -r n_open_below | first 5 | select id branch n_open_below} \\
        \addlinespace[1pt]
        \textbf{7} & Which method branched the most? &
        \qin{nodes | where kind != leaf | group-by applied | count | sort-by -r count} \\
        \addlinespace[1pt]
        \textbf{8} & Any stuck or failed proof tasks? &
        \qin{tasks | where status != committed} \\
        \addlinespace[1pt]
        \textbf{9} & Query and apply proof methods automatically &
        \qin{do 'frontier | get methods | flatten | where label =~ "pat" | submit'} \\
        \bottomrule
    \end{tabular}%
    }
\end{table*}

%% file: chapters/4-evaluation.tex
\section{Evaluation}
\label{sec:eval}

\input{tables/tab2-benchmark}

\noindent Our evaluation demonstrates that 
\tool can achieve full
end-to-end proof automation for large-scale security protocols,
including some of the most challenging
protocols that no prior work has automated
(\S\ref{sec:eval-e2e}).
\tool substantially outperforms
state-of-the-art proof search techniques
on complex protocols (\S\ref{sec:eval-sota}).
Our ablation study shows that both the
\tool interface and the coordinator
reduce proof time and cost (\S\ref{sec:eval-ablation}).

\subsection{Experiment Setup}
\label{sec:eval-setup}

\para{Benchmark}
As shown in \autoref{tab:benchmark},
we construct a comprehensive benchmark of 22 protocols.
Of these, 16 are from \cite{cosler2026RLAgent}, ranging
from classic protocols to state-of-the-art ones, such as
5G AKA (CCS'18)~\cite{Verify5GAuth}, WPA2 (USENIX Sec'20)~\cite{VerifyWPA2}, and
SPDM (USENIX Sec'23)~\cite{VeirfySPDM}.
To make the benchmark challenging, we also include RFID
and another 5 state-of-the-art protocols:
ADEM (CCS'23)~\cite{ADEM},
DP3T and ROBERT (USENIX Sec'23)~\cite{VerifyDP3TAndRobert},
5G Handover N2 (WiSec'21)~\cite{Verify5GHandover},
and Apple's iMessage PQ3 (USENIX Sec'25)~\cite{VerifiyiMessage}.
Proving these protocols requires substantial manual effort
to construct source and helper lemmas
and write custom heuristics that guide the proof search.

For each protocol in \autoref{tab:benchmark},
we provide only its \tamarin model
and target properties to \tool.
We derive this input from the original model by
removing source lemmas and all proof guidance, which includes
custom heuristics, lemma annotations like \tcode{use\_induction},
and comments that may contain potential hints.
We also remove every lemma annotated with reuse,
which the original proofs use as helper lemmas,
and keep the remaining lemmas as target properties.

\para{Configuration}
Each experiment run was conducted using a Google Compute Engine n4-highcpu-16 virtual machine
with 16 vCPUs, 32 GB of RAM, and a 110 GB {Hyperdisk Balanced} disk. 
We instantiate \tool with a single coding agent
with Claude Opus 5.5 (high effort) provided by the Claude Code non-interactive 
mode~\cite{anthropic2026opus55, anthropic2026claudecodeheadless}. 
The agent is instructed to follow a two-phase workflow:
(1) resolving partial deconstructions (if needed) by introducing
and proving a source lemma, and
(2) proving or disproving the target property.
The default proof strategy is depth-first search (DFS):
the agent explores one proof branch at a time until it is closed,
using individually justified proof methods.
Existing rules, restrictions, and lemmas must remain unchanged;
only adding fresh action facts to existing MSR rules is allowed.
Finally, the agent reports the verdict 
returned by the Tamarin backend.
During all the proof runs completed by \tool,
the only available tool is the \tool CLI,
and any \tamarin built-in automation
(\ie, {\small\texttt{-{}-auto-sources}} for source lemma construction and
the {\small\texttt{autosolve}} tactic)
is prohibited.

\para{Sandbox}
To prevent agents from being exposed to answers, previous run results, or other hints from the workspace, we deployed
system-level sandboxing with Bubblewrap~\cite{bubblewrap} on the evaluation machines to isolate each run and provide 
controlled context such as prompts, the source model, and
proof references for agents to read. Each run has its own user, PID, IPC, and UTS namespaces.

\para{Metrics}
We report three metrics:
the number of target properties proved,
the end-to-end wall-clock time,
and the API cost in US dollars.
We report them per protocol or per property
in the corresponding evaluations.

\input{figures/fig4-overall-results}

\subsection{End-to-end Evaluation of \tool}
\label{sec:eval-e2e}

\noindent
Since no prior work, to our knowledge, automates \tamarin proofs end to end,
we use
vanilla Claude Code with Opus 5.5~\cite{anthropic2026opus55}
as our baseline.
It uses \tamarin's web GUI the way a human user would.
Comparing \tool against this baseline
separates what the coding agent
achieves on its own from what
\tool achieves.

For each property of each protocol, we give both the baseline and \tool
a 2-hour timeout and a limit of 600 LLM turns.
The only exception is
the \tcode{Secrecy} property of Apple's iMessage PQ3.
According to the original paper~\cite{VerifiyiMessage},
this property combines three secrecy properties:
message secrecy, forward secrecy, and post-compromise security.
We therefore triple its budget to 6 hours and 1800 turns.

\para{Results}
As shown in \autoref{fig:e2e-results}, 
\tool substantially outperforms
the baseline in 
\textbf{(1)}
the number of properties proved, 
\textbf{(2)}
proof time, 
and \textbf{(3)}
cost.
\tool proves all 141 target properties and completes
all 22 protocols, 
whereas the baseline proves only 
121 properties and completes 13 protocols.
On the 13 protocols proved
by both the baseline and \tool,
\tool reduces the total proving time by 53.2\%
(6.7\,h vs. 3.1\,h)
and the cost by 69.1\%
(\$198 vs. \$61).

\tool efficiently
verifies state-of-the-art protocols as shown in \autoref{tab:benchmark}.
These flagship case studies (\#10--22)
are usually
built from large protocol standards and often take experts
person-months of manual effort to model
and verify.
For example, 5G AKA is modeled from
the 3GPP standards (over 700 pages). 
For the proof heuristics alone, the authors report that
``\emph{the effort of writing such generic proof strategies represents several
person-months}''~\cite{Verify5GAuth}.
In contrast, without any of these heuristics, 
\tool automates the proofs in
only 1h 05m.
Similarly, SPDM~\cite{VeirfySPDM} took 
its authors 6--7 person-months
to model and verify,
whereas \tool automates all its proofs
in about 15h.
For Apple's iMessage PQ3, 
whose nested loops complicate induction 
and require nontrivial auxiliary lemmas, 
the authors estimate that 
``\emph{proving took
around 2.5 person-months of work}''~\cite{VerifiyiMessage}. 
\tool completes all five target properties in 8 h 29 min.

{At the property level,} according to \autoref{fig:e2e-latency} and \autoref{fig:e2e-cost},
the median property takes \tool 10.7 minutes and \$2.60,
against {23.7} minutes (2.2$\times$ faster) and \$11.05 (4.3$\times$ cheaper)
for Claude Code.
These gains hold across protocols as shown in \autoref{tab:e2e-ablation}:
\tool lowers cost on all 22 protocols 
and latency on 21 of them.
For example, 
both agents prove ADEM and 5G AKA in full.
On ADEM, \tool reduces latency by 62.4\% and cost by 75.0\%.
On 5G AKA, it reduces them by 46.1\% and 70.4\%.
The only exception is the latency on Apple's iMessage PQ3,
where Claude Code fails two of the five properties, so its
latency is lower.

\para{Analysis of failures}
We analyze the failure cases
of Claude Code that include
20 failed property proofs spanning 9 protocols.
The failures fall into two
patterns:
First, Claude Code fails to complete some
proofs within its budget due to
slow interactions with \tamarin's web GUI.
Each click returns a snapshot
of the page's accessibility tree,
from which the agent must extract
the updated proof state and available proof methods.
On the 121 properties it can verify,
42\% of its tool calls are spent on filtering such page content
and another 19\% on fetching or waiting
for pages, leaving only 31\% on the proof.
On large proofs Claude Code exhausts
its budget before finishing.
Second, {heavy proofs stall the GUI.}
This accounts
for the other 6 failures.
For example, for SPDM, 
the GUI shows 168 partial
deconstructions only on its refined-sources page, 
which lists all 539
cases with a graph each.
The browser's memory usage grew to 17\,GB without
finishing loading and never loaded another page, so the agent could not even
upload a fixed theory.

\tool avoids both problems by 
interacting with \tamarin{} 
via its REPL 
interface (\S\ref{sec:interface}) 
rather than web GUI.

\subsection{Comparison with State of the Art}
\label{sec:eval-sota}

\noindent
We compare \tool 
against existing state-of-the-art 
approaches 
that partially automate
the proof workflow. We consider 
two representative baselines: 
\textbf{(1)} the automated source-lemma generation technique of Cortier 
\etal~\cite{cortier2022sources}, 
which has been integrated into \tamarin 
and 
\textbf{(2)} AlphaZero-style reinforcement-learning-guided 
proof search~\cite{cosler2026RLAgent}, 
which targets the proof search stage.

\input{tables/tab3-source-decomposition}

\para{Source lemma construction}
We first compare \tool with the automated
source-lemma generation technique
of Cortier \etal~\cite{cortier2022sources},
which \tamarin provides as \tcode{-{}-auto-sources}.
Since this baseline is designed specifically
to resolve partial deconstructions,
we select all cases
from \autoref{tab:benchmark} that require
source lemmas.
We evaluate \textbf{(1)} whether the generated source lemmas
resolve the partial deconstructions
and \textbf{(2)} whether \tamarin's built-in automation
(\tcode{-{}-prove}) can then prove these lemmas.
As shown in \autoref{tab:source-lemmas},
the baseline resolves the partial deconstructions
in only 5 of the 10 cases.
On 5G AKA and PKCS11 AEAD, the precomputation times out,
and on SPDM and iMessage PQ3, it runs out of memory.
On FOO Eligibility, it even leaves more partial
deconstructions than using no source lemma at all.
Of the five resolved cases, \tamarin proves
the generated source lemmas in four and times out on WPA2.
Overall, \tamarin's built-in automation generates and proves
source lemmas for 4 of the 10 protocols,
whereas \tool succeeds on all of them.

\input{tables/tab4-rl-comparison}

\para{Proof search}
Recent work~\cite{cosler2026RLAgent} introduces
AlphaZero-style reinforcement learning (RL)
to guide \tamarin's proof search.
It was applied to state-of-the-art protocols such as 5G AKA and SPDM,
so we take it as our baseline.

We reuse the 16 cases from the benchmark of~\cite{cosler2026RLAgent}
and divide them into two groups:
classical protocols (\#1--8) and complex ones (\#9--16).
Since the baseline covers only proof search
and neither constructs nor proves helper lemmas,
we provide all source and helper lemmas up front
for a fair comparison.
Specifically,
we keep every property in the original \tamarin model
together with its \tcode{reuse} and \tcode{hide\_lemmas} annotations.
We then remove all comments, \tcode{tactics}, and oracles,
set the default heuristic to \tcode{s},
and feed the resulting \tamarin models to \tool.
Throughout, none of \tamarin's 
built-in automation techniques
are available.
Following~\cite{cosler2026RLAgent},
we report the protocol-level wall-clock time,
that is, the longest completion time
among the solved properties of a protocol.

As shown in \autoref{tab:rl-tool-comparison},
\tool is faster than RL-guided search
on 7 of the 8 complex protocols.
\tool proves every property of all the complex protocols,
whereas RL-guided search fails on three of them,
namely 5G Handover XN, SPDM, and WPA2,
for which it does not prove all the properties.
However, \tool is slower than RL-guided search on classical protocols
because their proofs are easier: RL-guided search finds most of them
within seconds, while \tool incurs the latency of LLM inference,
so RL is faster, though by less than three minutes.

Because~\cite{cosler2026RLAgent} does not complete all the proofs
on these three protocols,
and does not report
which property takes the longest time,
we cannot compute the exact speedup.
Instead, we divide the time of the longest property RL solves
by the time of the longest property \tool solves.
This ratio is a lower bound on \tool's speedup,
as RL's time excludes the properties it fails to prove.
Under this bound, \tool is at least
\textbf{6.3$\times$}, \textbf{23.7$\times$}, and
\textbf{80.4$\times$}
faster on 5G Handover XN, SPDM, and WPA2, respectively.

\input{tables/tab5-e2e-ablation}

We further compare \tool with RL-guided
search on two types of properties: \emph{universal} and \emph{existential}.
Although RL achieves good performance on universal properties
(154/164 proved),
it struggles with proving existential properties
in complex protocols (21/48 proved), while \tool proves
all 48.

By reliably proving both existential and universal
properties, \tool offers a practical approach
for end-to-end protocol modeling and verification.
While universal properties usually
{express the security goals}, such as secrecy,
existential properties are commonly used as sanity checks
to establish confidence that the protocol is 
modeled faithfully (\eg, the protocol model has the
intended legal traces).
Such checks become {more}
important as protocols {grow more} complex.

The RL numbers in \autoref{tab:rl-tool-comparison}
are those reported in~\cite{cosler2026RLAgent}.
These results come from the best-performing configuration
for each protocol,
so they reflect the strongest performance of
RL-guided search
and make a conservative baseline.
We also attempted to compare with
SmartVerif~\cite{xiong2020smartverif}, an earlier RL approach
that uses a DQN to guide \tamarin's proof search.
However, its implementation and {the \tamarin models used in its evaluation}
are not available.

\subsection{Ablation Study}
\label{sec:eval-ablation}

\noindent
We conduct an ablation study of
our two key designs: \tool interface (\S\ref{sec:interface}) and 
asynchronous coordinator (\S\ref{sec:coordinator}).
We compare three configurations, all driven by the same
agent (Claude Code with Opus 5.5): 
\textbf{(1)} {the} baseline, where the agent
directly interacts with \tamarin through its native GUI,
\textbf{(2)} \toolsync, 
{where the agent drives \tool's 
interface synchronously,
without the coordinator,} and
\textbf{(3)} the complete \tool,
including both the interface and the asynchronous
coordinator. The incremental comparison allows us to quantify the contribution of each component.

\para{Effect of the \tool interface}
As shown in Table~\ref{tab:e2e-ablation},
the \tool interface
substantially reduces both wall-clock latency and API
cost compared with the baseline.
Summed over all protocols,
total latency drops from 76.2\,h to 47.6\,h (-37.5\%),
and total cost from \$2253 to \$696 (-69.1\%),
even though \toolsync proves 138 of the 141 properties
whereas the baseline proves only 121.
Cost decreases in all 22 protocols, and latency in all
except Apple's iMessage PQ3 and DP3T.
The median per-protocol change is -45.3\% in latency and -65.1\% 
in cost.
On PQ3,
both \toolsync and the baseline
prove three of the five properties.
On the remaining two, \toolsync makes more
progress before hitting the time budget, while the baseline
exhausts its LLM turn budget much earlier
because of its heavy interaction with the GUI.
Similarly, on DP3T the baseline runs out of its turn
budget after proving only one of the two properties,
whereas \toolsync proves both.
In both cases, the baseline's lower latency reflects fewer
completed proofs.

{\autoref{fig:e2e-strip} explains these savings.
Instead of reading the entire proof state from the GUI,
the agent uses the 
\lang to read only the relevant proof state.
It therefore proves a property with fewer tool calls
(median 172 vs.\ 72.5, \autoref{fig:e2e-tool-calls})
and with a smaller context in each API call
(median 160k vs.\ 95k tokens, \autoref{fig:e2e-context}).
Since API cost grows with the context processed in every call,
the two reductions together explain why cost falls more than latency.}

\input{figures/fig5-e2e-strip}

\input{figures/fig6-e2e-cpu-scaling}

\para{Effect of the coordinator}
Enabling the asynchronous coordinator further improves
efficiency on top of {\toolsync}.
\tool reduces latency in 
18 of 22
protocols and cost in
20 of 22.
{The median per-protocol change is -20.1\% 
in latency and -20.6\% in cost.}
Summed over all protocols,
total latency drops from
47.6\,h to 41.2\,h (-13.4\%),
and total cost from 
{\$696 to \$569 (-18.3\%)}.
The gains concentrate on the state-of-the-art protocols in the upper block of
Table~\ref{tab:e2e-ablation}.
{\tool is the only configuration that completes the proof of
Apple's iMessage PQ3. It proves all five properties, whereas \toolsync and the baseline
each prove only three.}
On DP3T, ROBERT, and the two 5G Handover models,
\tool cuts latency by
17\% to 45\%, and cost falls with it.

\autoref{fig:e2e-cpu-scaling} shows where these savings come from.
The coordinator applies proof methods to different proof tree nodes
concurrently.
\tool thus uses 2.7 seconds of \tamarin-engine CPU time per second of wall-clock time,
compared with 1.4 for \toolsync.
It spends more engine CPU time than \toolsync
(112.0\,h vs.\ 66.6\,h, \autoref{fig:e2e-cpu})
but finishes in less wall-clock time.

To isolate the effect of the worker pool,
we use the proof journal (\S\ref{sec:journal})
to replay each recorded proof with 1 to 8 workers, without the agent.
\autoref{fig:worker-scaling} shows that the speedup depends on the shape of the proof.
Interestingly, this reveals {different potential speedups}
for the two types of properties.
Proofs of universal properties must close every branch,
and they replay 3.5\texttimes{} faster with eight workers than with one.
Proofs of existential properties follow a single branch to one trace.
Each step then waits for the previous one,
so extra workers bring no speedup.

%% file: tables/tab2-benchmark.tex
\begin{table*}[t]
  \centering
% Prior-automation marks (\fullcirc, \halfcirc, \emptycirc) are defined in defs.tex.
\caption{\textbf{Benchmark summary.}
Protocols are grouped into classical (\#1--9) and
complex (\#10--22).
{\text{\#Property} counts the target properties, excluding source lemmas
and \tcode{reuse} helper lemmas.}
\textsc{Heu}, \textsc{SL}, and \textsc{HL} show whether the original, human-authored proof guidance
requires custom search heuristics, source lemmas, and reusable helper lemmas, respectively.
They reflect how challenging it is to verify the protocol.
Each mark also shows how much prior work automates that guidance,
\eg, RL-guided proof search~\cite{cosler2026RLAgent} for heuristics
and \tcode{-{}-auto-sources}~\cite{cortier2022sources} for source lemmas.
\fullcirc{}, \halfcirc{}, and \emptycirc{} mark guidance that prior work automates fully, partially, or not at all.
\textsc{Prior} is \fullcirc{} when prior work fully automates all guidance a protocol needs, and \emptycirc{} otherwise.
Time and Cost report \tool's end-to-end wall-clock time and API cost.
}
\label{tab:benchmark}
\footnotesize
\setlength{\tabcolsep}{4pt}
% Booktabs rule padding breaks the | rule, so the body rules have none and
% struts in the adjacent rows restore the spacing.
\newcommand{\padtop}{\rule{0pt}{\dimexpr\ht\strutbox+\belowrulesep\relax}}
\newcommand{\padbot}{\rule[-\dimexpr\dp\strutbox+\aboverulesep\relax]{0pt}{0pt}}
\resizebox{0.8\textwidth}{!}{%
\begin{tabular}{@{}l l r c c c c c c r r@{}}
  \toprule
  \multirow{2}{*}{\#} & \multirow{2}{*}{\text{Protocol}} & \multirow{2}{*}{\text{LOC}} & \multirow{2}{*}{\text{\#Property}} & \multicolumn{3}{c}{Proof Challenges} & \multicolumn{2}{c}{{Full Automation}} & \multirow{2}{*}{Time} & \multirow{2}{*}{{Cost (\$)}} \\[2pt]
  \cmidrule(l{1.5pt}r{1.5pt}){5-7}\cmidrule(l{1.5pt}r{1.5pt}){8-9}
  & & & & \textsc{Heu} & \textsc{SL} & \text{HL} & \textsc{Prior} & \tool & & \\
  \specialrule{\lightrulewidth}{\aboverulesep}{0pt}
  1    & UM PFS                                      & 72         & 2              &             &             &             & \fullcirc  & \fullcirc & 2m 48s & 0.73\padtop \\
  2    & FOO Eligibility                             & 75         & 2              &             & \emptycirc  &             & \emptycirc & \fullcirc & 9m 59s & 3.14 \\
  3    & Tutorial                                    & 88         & 4              &             &             &             & \fullcirc  & \fullcirc & 2m 28s & 1.07 \\
  4    & NAXOS eCK                                   & 91         & 1              &             &             &             & \fullcirc  & \fullcirc & 6m 06s & 2.08 \\
  5    & NAXOS eCK PFS                               & 91         & 1              &             &             &             & \fullcirc  & \fullcirc & 2m 32s & 0.57 \\
  6    & KAS2 eCK                                    & 97         & 1              &             &             &             & \fullcirc  & \fullcirc & 1m 30s & 0.61 \\
  7    & YubiKey~\cite{VerifyYubikey}                & 87         & 4              &             &             & \emptycirc  & \emptycirc & \fullcirc & 15m 26s & 4.08 \\
  8    & RFID                                        & 103        & 6              &             &             & \emptycirc  & \emptycirc & \fullcirc & 20m 12s & 8.12 \\
  9    & YubiKey HSM~\cite{VerifyYubikey}            & 140        & 1              &             &             & \emptycirc  & \emptycirc & \fullcirc & 3m 29s & 1.23\padbot \\
  \specialrule{\lightrulewidth}{0pt}{0pt}
  10   & Signal~\cite{linker2025looping}             & 147        & 2              & \fullcirc   &             & \emptycirc  & \emptycirc & \fullcirc & 13m 32s & 4.05\padtop \\
  11   & PKCS11 AEAD~\cite{VerifyPKCS11}             & 182        & 2              &             & \emptycirc  & \emptycirc  & \emptycirc & \fullcirc & 16m 37s & 6.08 \\
  12   & WireGuard                                   & 189        & 5              & \fullcirc   &             & \emptycirc  & \emptycirc & \fullcirc & 12m 07s & 5.27 \\
  13   & ADEM~\cite{ADEM}                            & 331        & 11             & \emptycirc  &             & \emptycirc  & \emptycirc & \fullcirc & 26m 34s & 9.27 \\
  14   & 5G Handover EPS N26~\cite{Verify5GHandover} & 409        & 7              & \fullcirc   & \fullcirc   &             & \fullcirc  & \fullcirc & 26m 18s & 8.11 \\
  15   & DP3T~\cite{VerifyDP3TAndRobert}             & 396        & 2              & \emptycirc  &             &             & \emptycirc & \fullcirc & 38m 32s & 21.90 \\
  16   & Apple's iMessage PQ3~\cite{VerifiyiMessage} & 402        & 5              & \emptycirc  & \emptycirc  & \emptycirc  & \emptycirc & \fullcirc & 8h 29m & 92.37 \\
  17   & ROBERT~\cite{VerifyDP3TAndRobert}           & 482        & 2              & \emptycirc  & \fullcirc   &             & \emptycirc & \fullcirc & 28m 59s & 14.83 \\
  18   & 5G AKA~\cite{Verify5GAuth}                  & 508        & 6              & \fullcirc   & \emptycirc  & \emptycirc  & \emptycirc & \fullcirc & 1h 05m & 21.01 \\
  19   & 5G Handover XN~\cite{Verify5GHandover}      & 1100       & 14             & \halfcirc   & \fullcirc   & \emptycirc  & \emptycirc & \fullcirc & 3h 54m & 101.86 \\
  20   & 5G Handover N2~\cite{Verify5GHandover}      & 1333       & 17             & \emptycirc  & \fullcirc   & \emptycirc  & \emptycirc & \fullcirc & 6h 21m & 106.52 \\
  21   & WPA2~\cite{VerifyWPA2}                      & 1323       & 14             & \halfcirc   & \halfcirc   & \emptycirc  & \emptycirc & \fullcirc & 2h 24m & 48.73 \\
  22   & SPDM~\cite{VeirfySPDM}                      & 2389       & 32             & \halfcirc   & \emptycirc  & \emptycirc  & \emptycirc & \fullcirc & 15h 14m & 107.12\padbot \\
  \specialrule{\heavyrulewidth}{0pt}{\belowbottomsep}
\end{tabular}
}
\end{table*}

%% file: figures/fig4-overall-results.tex
\begin{figure*}[t]
\centering
\begin{subfigure}[t]{0.32\textwidth}
\centering
\includegraphics[width=\linewidth]{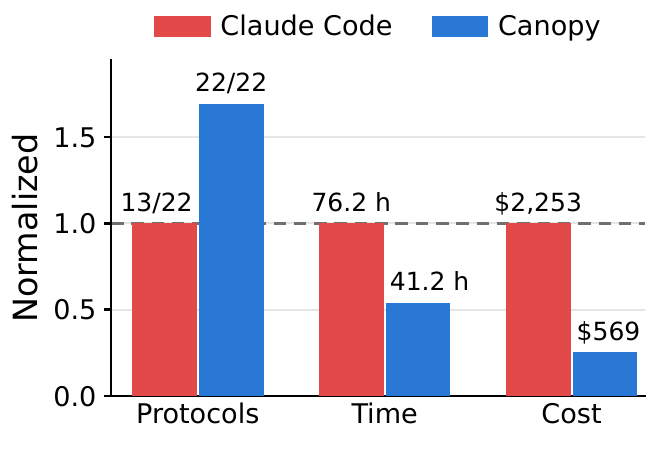}
\caption{Overall result}
\label{fig:e2e-overview}
\end{subfigure}%
\hfill
\begin{subfigure}[t]{0.325\textwidth}
\centering
\includegraphics[width=\linewidth]{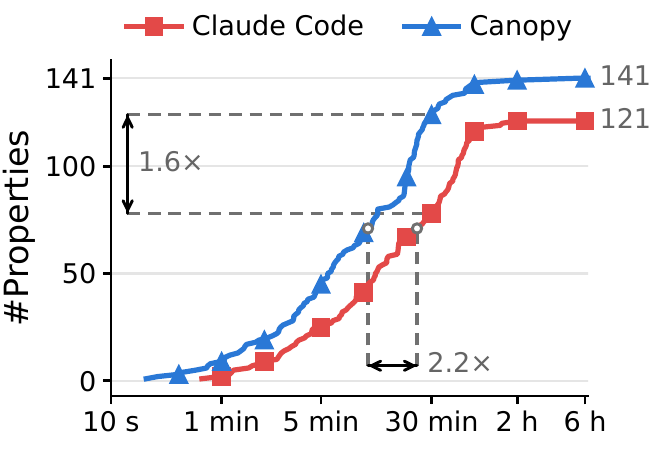}
\caption{Latency}
\label{fig:e2e-latency}
\end{subfigure}%
\hfill
\begin{subfigure}[t]{0.32\textwidth}
\centering
\includegraphics[width=\linewidth]{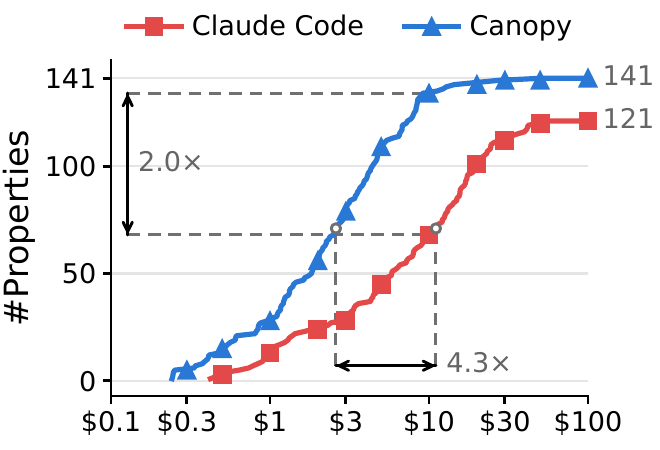}
\caption{Cost (\$)}
\label{fig:e2e-cost}
\end{subfigure}%
  \caption{\textbf{End-to-end comparison of \tool and Claude Code.}
    The Claude Code baseline interacts with 
    \tamarin through \tamarin's web GUI.
    The evaluation covers 141 target 
    properties across 22 protocols in \autoref{tab:benchmark}.
    \textbf{(a)}:~Case studies with every property proved, and total wall-clock time and
    API cost over all properties.
    \textbf{(b)} and \textbf{(c)}:~Number of properties proved within a given per-property latency or cost.
    Failed runs are excluded, so each curve ends at its solve count
    (141 vs. 121).
    Vertical arrows (\gvarrow) mark the budget where \tool{} leads
    most, with \textbf{1.6\texttimes} as many properties within 30\,min and \textbf{2.0\texttimes} within
    \$10. Horizontal arrows (\gharrow) compare the median properties (\ie, the time or cost by which each approach has proved half of the properties), which take
    \textbf{{2.2}\texttimes} less time and \textbf{{4.3}\texttimes} less cost.}
\label{fig:e2e-results}
\end{figure*}

%% file: tables/tab3-source-decomposition.tex
\begin{table}[t]
\centering
\caption{{\textbf{Source lemma construction.}
A filled circle (\fullcirc) means the run succeeds.
T/O means the run exceeds the 2\,h time limit.
OOM means the run ran out of memory on a 32\,GB machine.
A dash means the column does not apply.}}
\label{tab:source-lemmas}
\footnotesize
\setlength{\tabcolsep}{3pt}
\resizebox{\columnwidth}{!}{%
\begin{tabular}{@{}l l c c c c@{}}
  \toprule
  \multirow{2}{*}{\#} & \multirow{2}{*}{Protocol} & \multicolumn{2}{c}{Resolved} & \multicolumn{2}{c}{Proved} \\
  \cmidrule(lr){3-4}\cmidrule(lr){5-6}
     &                      & \texttt{-{}-auto-sources} & \tool       & \texttt{-{}-prove} & \tool \\
  \midrule
  1  & ROBERT               & \fullcircle              & \fullcircle & \fullcircle       & \fullcircle \\
  2  & PKCS11 AEAD          & T/O                      & \fullcircle & --                & \fullcircle \\
  3  & 5G AKA               & T/O                      & \fullcircle & --                & \fullcircle \\
  4  & SPDM                 & OOM                      & \fullcircle & --                & \fullcircle \\
  5  & FOO Eligibility      & 120 left                 & \fullcircle & --                & \fullcircle \\
  6  & Apple's iMessage PQ3 & OOM                      & \fullcircle & --                & \fullcircle \\
  7  & WPA2                 & \fullcircle              & \fullcircle & T/O               & \fullcircle \\
  8  & 5G Handover XN       & \fullcircle              & \fullcircle & \fullcircle       & \fullcircle \\
  9  & 5G Handover N2       & \fullcircle              & \fullcircle & \fullcircle       & \fullcircle \\
  10 & 5G Handover EPS N26  & \fullcircle              & \fullcircle & \fullcircle       & \fullcircle \\
  \bottomrule
\end{tabular}%
}
\end{table}

%% file: tables/tab4-rl-comparison.tex
\begin{table}[t]
\centering
\caption{\textbf{Comparison between RL-guided proof search and \tool.}
The top part lists the hardware, with RL's as reported by its authors.
The bottom part gives each approach's wall-clock time $t$ per protocol.
Total is the number of universal ($\forall$) and existential ($\exists$) properties,
and parentheses give the number proved when not all are,
\eg, (30\,$\forall$, 7\,$\exists$) for RL on SPDM (row~15) means it proves 30 of 31 $\forall$ and 7 of 18 $\exists$ properties.
}
\label{tab:rl-tool-comparison}

\footnotesize
\setlength{\tabcolsep}{4pt}
% Proved lemmas per type, for a method that leaves some unproved.
\newcommand{\counts}[2]{{\scriptsize(#1\,$\forall$, #2\,$\exists$)}}
% Light rule between protocols, so the group rules stand out.
\newcommand{\protosep}{\arrayrulecolor{black!25}\cmidrule{1-7}\arrayrulecolor{black}}
% Hardware group: keeps its own table style, separated like the original groups.
\begin{tabular*}{\linewidth}{@{\extracolsep{\fill}}llll@{}}
\toprule
\multicolumn{4}{c}{\text{Hardware Configuration}} \\
\midrule
Approach & GPU & CPU & RAM \\
\midrule
RL~\cite{cosler2026RLAgent} & 1$\times$A100 (40\,GB) & $\leq$64 cores, AMD Rome 7742 & 250\,GB \\
\tool{} & none & 16 vCPUs, GCE n4-highcpu-16 & 32\,GB \\
% Space above the double rule, matching booktabs' usual gap before a rule.
\addlinespace[\aboverulesep]
\end{tabular*}\par\nointerlineskip
% Results: the original table, continuing the same frame.
% Slightly wider gap between the two lines of the double rule (local to this float).
\setlength{\doublerulesep}{2.5pt}
%%%%%%% Table Start %%%%%%%%%%%%%%%
\begin{tabular*}{\linewidth}{@{\extracolsep{\fill}}rlccrrr@{}}
% Double rule marks the boundary between the two groups.
\midrule\midrule
\multirow{2}{*}[-0.5ex]{\#} & \multirow{2}{*}[-0.5ex]{Protocol} & \multirow{2}{*}[-0.5ex]{Type} & \multirow{2}{*}[-0.5ex]{Total} & \multicolumn{2}{c}{Time} & \multirow{2}{*}[-0.5ex]{Speedup} \\
\cmidrule(lr){5-6}
& & & & RL & \tool{} & \\
\midrule
\multirow{2}{*}{1}  & \multirow{2}{*}{FOO Eligibility} & $\forall$ & 2  & \multirow{2}{*}{\textbf{31s}}     & \multirow{2}{*}{1m\,38s}           & \multirow{2}{*}{0.3$\times$} \\
                    &                                  & $\exists$ & 1  &                                   &                                    & \\
\protosep
2                   & KAS2 eCK                         & $\forall$ & 1  & \textbf{32s}                      & 1m\,47s                            & 0.3$\times$ \\
\protosep
3                   & NAXOS eCK                        & $\forall$ & 1  & \textbf{3m\,11s}                  & 4m\,50s                            & 0.7$\times$ \\
\protosep
4                   & NAXOS eCK PFS                    & $\forall$ & 1  & \textbf{22s}                      & 1m\,19s                            & 0.3$\times$ \\
\protosep
\multirow{2}{*}{5}  & \multirow{2}{*}{Tutorial}        & $\forall$ & 3  & \multirow{2}{*}{\textbf{18s}}     & \multirow{2}{*}{56s}               & \multirow{2}{*}{0.3$\times$} \\
                    &                                  & $\exists$ & 1  &                                   &                                    & \\
\protosep
6                   & UM PFS                           & $\forall$ & 2  & \textbf{18s}                      & 1m\,01s                            & 0.3$\times$ \\
\protosep
\multirow{2}{*}{7}  & \multirow{2}{*}{YubiKey}         & $\forall$ & 3  & \textbf{2m\,23s}                  & 3m\,40s                            & \multirow{2}{*}{0.7$\times$} \\
                    &                                  & $\exists$ & 1  & \counts{1}{1}                     & \counts{1}{1}                      & \\
\protosep
8                   & YubiKey HSM                      & $\forall$ & 4  & \textbf{49s}                      & 3m\,15s                            & 0.3$\times$ \\
\midrule
\multirow{2}{*}{9}  & \multirow{2}{*}{5G EPS N26}      & $\forall$ & 7  & \multirow{2}{*}{\textbf{3m\,25s}} & \multirow{2}{*}{3m\,55s}           & \multirow{2}{*}{0.9$\times$} \\
                    &                                  & $\exists$ & 1  &                                   &                                    & \\
\protosep
10                  & PKCS11 AEAD                      & $\forall$ & 4  & 25m\,17s                          & \textbf{5m\,52s}                   & \textbf{\boldmath4.3$\times$} \\
\protosep
\multirow{2}{*}{11} & \multirow{2}{*}{Signal}          & $\forall$ & 4  & \multirow{2}{*}{1h\,50m}          & \multirow{2}{*}{\textbf{11m\,26s}} & \multirow{2}{*}{\textbf{\boldmath9.6$\times$}} \\
                    &                                  & $\exists$ & 1  &                                   &                                    & \\
\protosep
\multirow{2}{*}{12} & \multirow{2}{*}{WireGuard}       & $\forall$ & 6  & \multirow{2}{*}{5m\,10s}          & \multirow{2}{*}{\textbf{4m\,50s}}  & \multirow{2}{*}{\textbf{\boldmath1.1$\times$}} \\
                    &                                  & $\exists$ & 2  &                                   &                                    & \\
\protosep
\multirow{2}{*}{13} & \multirow{2}{*}{5G AKA}          & $\forall$ & 9  & \multirow{2}{*}{19h\,48m}         & \multirow{2}{*}{\textbf{7m\,11s}}  & \multirow{2}{*}{\textbf{\boldmath165.4$\times$}} \\
                    &                                  & $\exists$ & 4  &                                   &                                    & \\
\protosep
\multirow{2}{*}{14} & \multirow{2}{*}{5G Handover XN}  & $\forall$ & 13 & 4h\,36m                           & \multirow{2}{*}{\textbf{43m\,56s}} & \multirow{2}{*}{\textbf{\boldmath$\geq$6.3$\times$}} \\
                    &                                  & $\exists$ & 7  & \counts{8}{1}                     &                                    & \\
\protosep
\multirow{2}{*}{15} & \multirow{2}{*}{SPDM}            & $\forall$ & 31 & 17h\,48m                          & \multirow{2}{*}{\textbf{45m\,05s}} & \multirow{2}{*}{\textbf{\boldmath$\geq$23.7$\times$}} \\
                    &                                  & $\exists$ & 18 & \counts{30}{7}                    &                                    & \\
\protosep
\multirow{2}{*}{16} & \multirow{2}{*}{WPA2}            & $\forall$ & 73 & 12h\,55m                          & \multirow{2}{*}{\textbf{9m\,38s}}  & \multirow{2}{*}{\textbf{\boldmath$\geq$80.4$\times$}} \\
                    &                                  & $\exists$ & 12 & \counts{71}{2}                    &                                    & \\
\bottomrule
\end{tabular*}
%%%%%%% Table Start %%%%%%%%%%%%%%%
\end{table}

%% file: tables/tab5-e2e-ablation.tex
\begin{table*}[tbp]
% Table cell for a run that did not prove all lemmas: #1 = time, #2 = lemmas proved
\newcommand{\partialcount}[1]{\,\textsubscript{\textcolor{red!65!black}{(#1)}}}
\newcommand{\partialrun}[2]{\cellcolor{red!8}#1\partialcount{#2}}
\centering
\caption{\textbf{Ablation study of end-to-end latency and cost per protocol}.
    {\toolsync} is compared against the baseline (vanilla Claude Code on \tamarin's web GUI),
    and \tool against {\toolsync}. 
    Green cells indicate reductions, with darker shades representing larger reductions.
    Column \# gives the total number of properties per protocol.
    \textcolor{black}{Red cells mark runs that did not prove all properties, with the number of
    properties proved as a parenthesized subscript,
    \textcolor{black}{\eg, for SPDM, 35h~32m\partialcount{25} means the baseline proved 25 of the 32 properties}.
    }
}
\label{tab:e2e-ablation}
\small
\setlength{\tabcolsep}{2.5pt}
\begin{tabular*}{\textwidth}{@{\extracolsep{\fill}}l c r r r r r r r r r r@{}}
  \toprule
  \multirow{2}{*}{Protocol} & \multirow{2}{*}{\#}
    & \multicolumn{5}{c}{Wall-clock latency}
    & \multicolumn{5}{c}{Cost (\$)} \\
  \cmidrule(lr){3-7}\cmidrule(lr){8-12}
                       &    & Baseline                 & \toolsync               & \multicolumn{1}{c}{$\Delta_{\textrm{interface}}$} & \tool   & \multicolumn{1}{c}{$\Delta_{\textrm{coord}}$} & Baseline & \toolsync & \multicolumn{1}{c}{$\Delta_{\textrm{interface}}$} & \tool  & \multicolumn{1}{c}{$\Delta_{\textrm{coord}}$} \\
  \midrule
  SPDM                 & 32 & \partialrun{35h 32m}{25} & 15h 42m                  & \cellcolor{green!60!black!60}-55.84\%            & 15h 14m & \cellcolor{green!60!black!60}-2.88\%               & 513.29   & 102.43     & \cellcolor{green!60!black!60}-80.04\%            & 107.12 & +4.59\% \\
  5G Handover N2       & 17 & \partialrun{11h 47m}{14} & \partialrun{10h 06m}{16} & \cellcolor{green!60!black!60}-14.34\%            & 6h 21m  & \cellcolor{green!60!black!60}-37.05\%              & 498.87   & 147.99     & \cellcolor{green!60!black!60}-70.33\%            & 106.52 & \cellcolor{green!60!black!60}-28.02\% \\
  Apple's iMessage PQ3 & 5  & \partialrun{4h 21m}{3}   & \partialrun{8h 49m}{3}   & +102.84\%                                        & 8h 29m  & \cellcolor{green!60!black!60}-3.75\%               & 282.76   & 97.11      & \cellcolor{green!60!black!60}-65.65\%            & 92.37  & \cellcolor{green!60!black!30}-4.88\% \\
  5G Handover XN       & 14 & \partialrun{8h 10m}{11}  & 4h 43m                   & \cellcolor{green!60!black!60}-42.23\%            & 3h 54m  & \cellcolor{green!60!black!60}-17.49\%              & 409.16   & 136.49     & \cellcolor{green!60!black!60}-66.64\%            & 101.86 & \cellcolor{green!60!black!60}-25.38\% \\
  WPA2                 & 14 & \partialrun{4h 16m}{13}  & 1h 55m                   & \cellcolor{green!60!black!60}-54.90\%            & 2h 24m  & +25.00\%                                           & 170.45   & 50.37      & \cellcolor{green!60!black!60}-70.45\%            & 48.73  & \cellcolor{green!60!black!30}-3.25\% \\
  DP3T                 & 2  & \partialrun{1h 01m}{1}   & 1h 11m                   & +16.39\%                                         & 38m 32s & \cellcolor{green!60!black!60}-45.41\%              & 52.87    & 47.29      & \cellcolor{green!60!black!30}-10.56\%            & 21.90  & \cellcolor{green!60!black!60}-53.68\% \\
  5G AKA               & 6  & 2h 00m                   & 1h 05m                   & \cellcolor{green!60!black!60}-46.14\%            & 1h 05m  & +0.07\%                                            & 70.92    & 25.17      & \cellcolor{green!60!black!60}-64.51\%            & 21.01  & \cellcolor{green!60!black!30}-16.55\% \\
  ROBERT               & 2  & \partialrun{2h 18m}{1}   & 37m 28s                  & \cellcolor{green!60!black!60}-72.77\%            & 28m 59s & \cellcolor{green!60!black!30}-22.64\%              & 20.75    & 18.07      & \cellcolor{green!60!black!30}-12.89\%            & 14.83  & \cellcolor{green!60!black!30}-17.93\% \\
  ADEM                 & 11 & 1h 11m                   & 36m 07s                  & \cellcolor{green!60!black!60}-48.86\%            & 26m 34s & \cellcolor{green!60!black!30}-26.47\%              & 37.02    & 11.87      & \cellcolor{green!60!black!60}-67.94\%            & 9.27   & \cellcolor{green!60!black!30}-21.91\% \\
  RFID                 & 6  & \partialrun{1h 03m}{5}   & 31m 26s                  & \cellcolor{green!60!black!60}-49.84\%            & 20m 12s & \cellcolor{green!60!black!60}-35.74\%              & 49.04    & 11.18      & \cellcolor{green!60!black!60}-77.20\%            & 8.12   & \cellcolor{green!60!black!30}-27.36\% \\
  5G Handover EPS N26  & 7  & 55m 41s                  & 28m 29s                  & \cellcolor{green!60!black!60}-48.86\%            & 26m 18s & \cellcolor{green!60!black!30}-7.64\%               & 25.29    & 10.05      & \cellcolor{green!60!black!60}-60.27\%            & 8.11   & \cellcolor{green!60!black!30}-19.32\% \\
  PKCS11 AEAD          & 2  & \partialrun{1h 06m}{1}   & 25m 41s                  & \cellcolor{green!60!black!60}-61.16\%            & 16m 37s & \cellcolor{green!60!black!30}-35.31\%              & 57.83    & 10.54      & \cellcolor{green!60!black!60}-81.77\%            & 6.08   & \cellcolor{green!60!black!30}-42.37\% \\
  Signal               & 2  & 41m 08s                  & 22m 10s                  & \cellcolor{green!60!black!60}-46.14\%            & 13m 32s & \cellcolor{green!60!black!30}-38.96\%              & 18.40    & 6.06       & \cellcolor{green!60!black!60}-67.06\%            & 4.05   & \cellcolor{green!60!black!30}-33.23\% \\
  YubiKey              & 4  & 29m 12s                  & 16m 00s                  & \cellcolor{green!60!black!60}-45.17\%            & 15m 26s & \cellcolor{green!60!black!15}-3.62\%               & 11.26    & 4.53       & \cellcolor{green!60!black!30}-59.79\%            & 4.08   & \cellcolor{green!60!black!15}-9.89\% \\
  \midrule
  WireGuard            & 5  & 18m 42s                  & 10m 25s                  & \cellcolor{green!60!black!30}-44.34\%            & 12m 07s & +16.33\%                                           & 8.78     & 4.79       & \cellcolor{green!60!black!30}-45.46\%            & 5.27   & +10.19\% \\
  FOO Eligibility      & 2  & 23m 21s                  & 10m 21s                  & \cellcolor{green!60!black!60}-55.71\%            & 9m 59s  & \cellcolor{green!60!black!15}-3.45\%               & 10.12    & 3.23       & \cellcolor{green!60!black!30}-68.08\%            & 3.14   & \cellcolor{green!60!black!15}-2.88\% \\
  UM PFS               & 2  & 6m 52s                   & 6m 18s                   & \cellcolor{green!60!black!15}-8.28\%             & 2m 48s  & \cellcolor{green!60!black!30}-55.57\%              & 1.75     & 1.68       & \cellcolor{green!60!black!15}-4.31\%             & 0.73   & \cellcolor{green!60!black!15}-56.64\% \\
  NAXOS eCK            & 1  & 10m 33s                  & 6m 06s                   & \cellcolor{green!60!black!30}-42.11\%            & 6m 06s  & \cellcolor{green!60!black!15}-0.25\%               & 4.72     & 2.29       & \cellcolor{green!60!black!30}-51.46\%            & 2.08   & \cellcolor{green!60!black!15}-9.27\% \\
  YubiKey HSM          & 1  & 9m 32s                   & 5m 56s                   & \cellcolor{green!60!black!30}-37.72\%            & 3m 29s  & \cellcolor{green!60!black!30}-41.31\%              & 3.61     & 1.75       & \cellcolor{green!60!black!30}-51.54\%            & 1.23   & \cellcolor{green!60!black!15}-29.43\% \\
  Tutorial             & 4  & 5m 30s                   & 4m 59s                   & \cellcolor{green!60!black!15}-9.39\%             & 2m 28s  & \cellcolor{green!60!black!30}-50.57\%              & 2.75     & 1.50       & \cellcolor{green!60!black!30}-45.54\%            & 1.07   & \cellcolor{green!60!black!15}-28.67\% \\
  KAS2 eCK             & 1  & 5m 16s                   & 2m 54s                   & \cellcolor{green!60!black!30}-45.12\%            & 1m 30s  & \cellcolor{green!60!black!30}-48.30\%              & 2.33     & 0.68       & \cellcolor{green!60!black!30}-70.69\%            & 0.61   & \cellcolor{green!60!black!15}-10.97\% \\
  NAXOS eCK PFS        & 1  & 3m 57s                   & 2m 10s                   & \cellcolor{green!60!black!30}-45.34\%            & 2m 32s  & +17.35\%                                           & 1.24     & 0.78       & \cellcolor{green!60!black!15}-37.13\%            & 0.57   & \cellcolor{green!60!black!15}-27.63\% \\
  \bottomrule
\end{tabular*}
\end{table*}

%% file: figures/fig5-e2e-strip.tex
\begin{figure}[t]
\centering
\begin{subfigure}[t]{0.49\columnwidth}
\centering
\includegraphics[width=\linewidth]{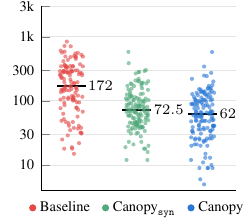}
\caption{Tool calls}
\label{fig:e2e-tool-calls}
\end{subfigure}%
\hfill
\begin{subfigure}[t]{0.49\columnwidth}
\centering
\includegraphics[width=\linewidth]{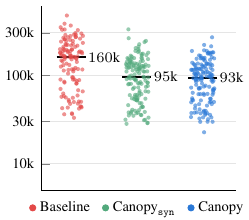}
\caption{Context tokens per API call}
\label{fig:e2e-context}
\end{subfigure}%
\caption{\textbf{Tool calls and context size per lemma.}
  Each data point is one lemma and each bar marks the median.}
\label{fig:e2e-strip}
\end{figure}

%% file: figures/fig6-e2e-cpu-scaling.tex
\begin{figure}[t]
\centering
\begin{subfigure}[t]{0.49\columnwidth}
\centering
\includegraphics[width=\linewidth]{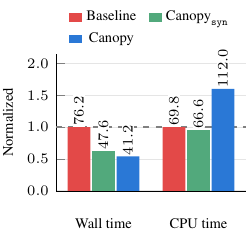}
\caption{Wall and CPU time (h)}
\label{fig:e2e-cpu}
\end{subfigure}%
\hfill
\begin{subfigure}[t]{0.49\columnwidth}
\centering
\includegraphics[width=\linewidth]{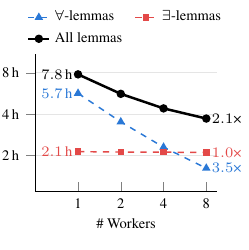}
\caption{Worker scaling}
\label{fig:worker-scaling}
\end{subfigure}%
\caption{{\textbf{Engine time and worker scaling.}
  \textbf{(a)}:~Bars are normalized to the baseline in each
  group
  and labeled with total hours.
  \textbf{(b)}:~Total wall-clock time of \tool with 1 to 8 workers.
  Left labels give the time with one worker and right labels the speedup with eight.}}
\label{fig:e2e-cpu-scaling}
\end{figure}

%% file: chapters/5-observation.tex
\section{Understanding \tamarin Proofs with \tool}
\label{sec:lessons}

\noindent
\tool records the full process of generating a proof from scratch,
including
the proof transcript and notes,
which provides valuable data for studying proofs.
We first
identify a taxonomy that groups most helper lemmas,
written by \tool or given in the reference proofs,
into a small number of semantic families
(\S\ref{sec:taxonomy}), inspired by previous work
on verifying distributed protocols~\cite{zhang2024invariant, zhang2025basilisk}.
Then we use a case study to trace
the reasoning behind a challenging proof.

\subsection{Helper Lemma Taxonomy}
\label{sec:taxonomy}

\para{Provenance}
\tamarin's backward search repeatedly asks where a term comes from.
A provenance lemma answers this question directly.
\textbf{(1)} {Resource provenance}
states that a protocol resource
used inside a loop was created before the loop
(\eg, \tcode{Start\_before\_Loop} in \autoref{fig:running-example}):

{\footnotesize
\begin{verbatim}
   All x #i. Use(x)@i ==> Ex #j. Create(x)@j & #j < #i
\end{verbatim}
}

\noindent
Without it, the backward search unrolls the loop,
whose rules re-emit the fact carrying the resource,
and may never terminate.
\textbf{(2)} {Compromise provenance}
states that the adversary learns a term only from
a reveal event, either of the term itself
or of a secret from which it was derived:

{\footnotesize
\begin{verbatim}
   All k #i. K(k)@i ==> Ex #j. Reveal(k)@j & #j < #i
\end{verbatim}
}

\noindent
Without such a lemma, \tamarin explores every way the adversary
could have computed a secret in every branch of the proof.
With it, the search replaces the derivation with a case split
over the compromise events.

\para{{Functional} dependency}
Many quantities in a protocol constrain one another
(\eg, a session identifier belongs to a single session).
A functional dependency lemma states that
whenever two action facts agree on a shared argument,
they also agree on a data argument
(\textbf{(1)} value dependency):

\begin{lstlisting}[style=spthy]
  All p q r #i #j. Make(p,q)@i & Make(p,r)@j ==> q = r
\end{lstlisting}

\noindent
\textbf{(2)} Temporal dependency concludes \tcode{\#i = \#j} instead.
The dependency usually rests on a fresh name in the shared argument,
which \tamarin knows is unique only after tracing both facts back to
the rule instance that created it.
With the lemma, the search unifies their values
or merges the two instances
as soon as the two facts appear,
instead of exploring them as independent branches.

\para{Structure}
A host's state often carries structured data
(\eg, a running transcript)
whose shape is fixed by the protocol design.
A structure lemma states that a term the protocol stores, sends, or agrees on
always has a particular form.
The SPDM reference proof~\cite{VeirfySPDM}
states that its transcript is always a collection of tagged messages,
one per protocol step:

{\footnotesize
\begin{verbatim}
   All t #i. Transcript(t)@i ==>
      Ex d c. t = <'Digest',d> + <'Cert',c>
\end{verbatim}
}
With the lemma, the search instantiates the shape immediately
instead of considering every way
the protocol or the adversary could have produced the term.

\para{Monotonicity}
A monotonicity lemma states that a quantity carried by
a resource only grows along a trace \wrt a well-founded order $\preceq$.
Such lemmas reflect a common design pattern in security protocols,
namely monotonic data structures, such as counters~\cite{VerifyYubikey} and
sequence numbers~\cite{Verify5GAuth}.
The lemma relates a historical state $\sigma$ of a resource
to its current state $\sigma'$, so its action facts usually
record both values.
The order $\preceq$
can be any well-founded relation.
For instance, the YubiKey model~\cite{VerifyYubikey}
uses
a user-defined uninterpreted predicate {\small\texttt{IsSmaller}}
over counters,
while the WPA2 model uses the
subterm relation $\sqsubset$~\cite{cremers2023subterm}
over packet numbers.

\subsection{Case Study: 5G Handover XN}
\label{sec:case-study}

\noindent
We use the 5G Handover XN~\cite{Verify5GHandover}
and its key-secrecy property \tcode{secret\_k\_gnb\_star}
to show how \tool arrives at a helper lemma
and how that lemma differs from the helpers in the original manual proof.
In this protocol, a phone moves from one base station to another.
The model derives a chain of keys,
each from the one before it:
\[
\text{\footnotesize\texttt{K\_SEAF}} \rightarrow \text{\footnotesize\texttt{K\_AMF}}
\rightarrow \text{\footnotesize\texttt{K\_gNB}} \rightarrow \text{\footnotesize\texttt{K\_gNB*}},
\]
starting from an \emph{anchor key} \tcode{K\_SEAF}
that the phone shares with the core network when it registers,
and ending with \tcode{K\_gNB*}, the key of the new base station.
The property \tcode{secret\_k\_gnb\_star} states that
the adversary does not learn \tcode{K\_gNB*}
unless the key itself, a key it is derived from,
or the secure channel was compromised.
\tamarin proves the property backwards, down the chain:
\[
\text{\footnotesize\texttt{K\_gNB*}} \rightarrow \text{\footnotesize\texttt{K\_gNB}}
\rightarrow \text{\footnotesize\texttt{K\_AMF}} \rightarrow \text{\footnotesize\texttt{K\_SEAF}}.
\]
Every branch of the proof therefore ends with the same goal,
namely whether the adversary knows \tcode{K\_SEAF}.
Ruling this out takes about 33 cases,
and \tamarin repeats them in every branch.
\tool noticed this repetition in the proof tree:
``\emph{These leaks aren't real attacks---they're just
a volume issue since every branch spawns \textasciitilde33 cases}''.
\tool then resolves this goal once,
with a compromise-provenance lemma (\S\ref{sec:taxonomy}):

\begin{lstlisting}[style=spthy]
lemma seaf_supi_secrecy [reuse, use_induction]:
  "(All a k u #i #j. KeyDerived(<'K_AMF',a>, k, a, u)@i
       & KU(k)@j ==> Ex X #r. Rev(X, <'K_SEAF',k>)@r 
       & #r < #j)"
\end{lstlisting}

\noindent
The action fact
\tcode{KeyDerived} marks the step where \tcode{K\_AMF}
is derived from an anchor key \tcode{k},
and \tcode{KU(k)} means the adversary knows \tcode{k}.
The lemma says the adversary knows an anchor key
only if it was revealed (\tcode{Rev}) earlier.
Proved once by induction,
it settles the goal in one step wherever it arises.

In contrast, the original model has no such helper lemma.
Its helper lemmas track the bookkeeping of sessions,
\eg, that every session in use was created earlier
(a resource-provenance lemma, \S\ref{sec:taxonomy}),
but none of them states when the adversary can learn the anchor key.
With the original helpers, the proof takes 1455 steps,
whereas with \tool's lemma it takes 297.

%% file: chapters/6-related-work.tex
\section{Related Work}
\para{Security protocol verifiers}
\tamarin~\cite{Tamarin} and \proverif~\cite{Proverif}
are the most widely used 
symbolic protocol verifiers.
They trade off automation against precision.
\proverif's abstractions give it better automation,
but they can introduce spurious attacks.
\tamarin offers an interactive mode for inspecting 
proof states,
but its constraint solver's proof search 
is usually computationally expensive.
Both tools are mainly used as automated verifiers.
In contrast, tools such as DY$^*$~\cite{DYstar} and Cryptis~\cite{cryptis}, 
which are embedded in
proof assistants F$^*$~\cite{Fstar} 
and Rocq~\cite{rocq2026} respectively,
require more manual effort.

We build \tool on \tamarin for two reasons.
First, it is widely used to verify large-scale, real-world protocols,
and over a decade of development has given it
rich features for modeling them.
Second, its interactive mode exposes the internal proof state,
which allows us to adapt it into a purely interactive theorem prover.
The closest work to ours 
is ShannonProver~\cite{shannonprover},
an agentic system built on EasyCrypt~\cite{EasyCrypt}.
Unlike \tamarin, EasyCrypt formalizes and verifies
security protocols in the computational model.
ShannonProver runs multiple agents during proof search.
Our evaluation uses a single agent,
but \tool's foundation supports multi-agent settings as well.
We also believe this foundation can be reused
to build agentic frameworks for other verifiers.

\para{Automated \tamarin proofs}
Prior work has automated specific kinds of 
\tamarin proof guidance,
namely helper lemmas and search heuristics.
Cortier \etal~\cite{cortier2022sources}
proposed a correct-by-construction method
for synthesizing source lemmas.
Linker \etal~\cite{linker2025looping} 
introduced a cyclic induction tactic
that eliminates the need for helper lemmas in some proofs
with inductive structure.
SmartVerif~\cite{xiong2020smartverif} was the first
to guide \tamarin's proof search with reinforcement learning,
using a Deep Q-Network.
More recently, Cosler \etal~\cite{cosler2026RLAgent}
combined learned guidance with Monte Carlo Tree Search (MCTS)
in an AlphaZero-style RL framework.
Their approach scales substantially better than prior work
and can fully automate proof search for 
some challenging proofs like 5G AKA.
However, training requires substantial computational resources,
and the approach performs much worse on
the existential properties used to check protocol
executability than on universal ones.
In this work, \tool
achieves higher and more balanced performance
across both kinds of properties.
More broadly,
it aims to automate the full verification workflow
instead of providing a single kind of proof guidance.

\para{Agentic modeling and proving}
Recent agents target auto-generation of formal proofs in Lean, Rocq, Dafny, and Verus~\cite{breen2026dafnyprover,liu2026numina,yang2025autoverus,AutoRocq,liu2026kverusscalableresilientformal}.
These agents use verifier feedback to iteratively refine tactics, annotations, proof scripts, and intermediate assertions or lemmas. These approaches may introduce invariants and auxiliary lemmas during refinement, but primarily address program- or mathematics-derived proof obligations.
Beyond agents that
directly construct formal proofs, 
a broader line of work uses formal-methods 
concepts and tools to support specification 
construction and bug finding. 
For example, Specula~\cite{cheng2026specula}
autonomously 
constructs TLA+ models and invariants from system code, 
validates them against execution traces, 
and applies model checking to discover 
bugs. FM-Agent derives 
natural-language function specifications from 
callers and performs scalable Hoare-style 
reasoning over large code bases, 
explicitly trading formal soundness 
or scalability~\cite{ding2026fm}.

{While \tool shows that proof construction
can be automated end-to-end, it remains open
whether coding agents can generate the formal models themselves
for complex security protocols such as SPDM and Apple's iMessage PQ3.
For these protocols, much of the effort lies beyond the proof,
in building a fine-grained symbolic model of the protocol
and formalizing the desired target properties.
Both steps still rely heavily on expert insight.}

%% file: chapters/7-conclusion.tex
\section{Conclusion}
\label{sec:conclusion}

\noindent
We present \tool,
an agentic system for end-to-end security protocol verification
that autonomously turns a protocol model and a target property
into a machine-checked proof.
Our evaluation shows that \tool efficiently automates
a wide range of challenging \tamarin proofs
and goes beyond representative prior work.
We envision protocol designers using \tool routinely,
so that they can focus on building faithful models of real-world protocols
without worrying about completing hard proofs manually.